\documentclass[11pt]{article}

\usepackage{amsmath,amsthm,latexsym,amssymb,amsfonts,epsfig,slashed}

\newcommand{\be}{\begin{equation}}
\newcommand{\ee}{\end{equation}}
\newcommand{\ba}{\begin{eqnarray}}
\newcommand{\ea}{\end{eqnarray}}

\title{{\sf Tetrad Gravity with Fermions}}
\author{{\sf T. Thiemann}$^{1,2}$\thanks{{\sf thomas.thiemann@fau.de}}\\
\\
{\sf $^1$ Inst. for Quantum Gravity, FAU Erlangen -- N\"urnberg,}\\
{\sf Staudtstr. 7, 91058 Erlangen, Germany}\\
{\sf $^2$ Erlangen Centre for Astroparticle Physics, FAU Erlangen -- N\"urnberg,}\\
{\sf Nikolaus-Fiebiger-Str. 2, 91058 Erlangen, Germany}
}
\date{{\small\sf \today}}

\makeatletter
\@addtoreset{equation}{section}
\makeatother

\begin{document}

\maketitle

{\sf

\begin{abstract}
In a seminal paper, Nelson and Teitelboim derived the canonical formulation 
of General Relativity coupled to fermions in the second order formulation,
that is, using the spin connection in the Lagrangian. This avoids torsion and 
thus perturbatively 
non-renormalisable 4-fermion interaction terms that are otherwise present 
in the first 
order formulation of General Relativity 
in which the connection is left as an independent variable 
in the Lagrangian.

In this contribution we slightly modify canonical analysis in two aspects:
First, in view of the chiral character of the standard model we work 
immediately with Weyl fermions rather than Dirac fermions. This makes 
the discussion of Dirac and Majorana mass terms as well as mixing matrices 
more transparent. Second, we insist on manifestly canonical (anti-) Poisson 
brackets throughout the canonical analysis which facilitates the classification 
of constraints into first and second class. This in particular displays 
the boost generator of the local Lorentz gauge symmetry as being a second 
class constraint as soon as fermionic Dirac mass terms are present. 
The second class partner constraint enforces that 
the zeroth tetrad vector field coincides with the future oriented 
timelike unit normal to the spacelike foliation of the manifold underlying 
the canonical analysis. This constraint is usually denoted by ``time gauge''
but when working with canonical rather than non-canonical Poisson brackets 
it acquires the role of  a second class constraint which is a 
{\it necessary} integral part of the 
constraint analysis whenever there are Dirac mass terms present 
and not just a {\it possible}, convenient gauge condition. 
\end{abstract}

\section{Introduction}
\label{s1}

In a seminal paper \cite{1}, the canonical formulation of General Relativity
coupled to fermions was carried out for the first time in the second order 
formulation. By this is meant that the Lagrangian is formulated in terms 
of a tetrad rather than a metric and that the Lorentz gauge group connection 
is the spin connection defined by the tetrad, whose {\it second order 
partial derivatives} 
therefore appear in its curvature. By constrast, in the Cartan formulation 
\cite{2} one considers the connection as an independent field so that no 
derivatives of the tetrad appear in the Lagrangian which depends on the 
curvature of that connection and thus only on {\it first order partial 
derivatives}. It is well known that the metric, tetrad and Cartan formulation 
are all equivalent in the absence of fermionic matter as one of the Euler
Lagrange equations demands that the connection coincides with spin connection
which by definition has no torsion.
However, in the presence of fermionic matter, the first order formulation 
yields a non-vanishing torsion proportional to a fermionic bilinear 
expression. 

The Hamiltonian formulation of Cartan theory therefore yields a term 
of fourth order in the fermions \cite{3} which is perturbatively 
non-renormalisable. This maybe considered as immaterial as even the vacuum 
contribution of GR is not renormalisable but in the spirit of minimality,
the tetrad formulation maybe considered as favourable. The tetrad formulation 
was also used in \cite{4} and rederived the results of \cite{1} 
by an indirect argument and using the self-dual formulation \cite{5}.
Both \cite{3,4} employed the so-called time gauge already in the 
Lagrangian, prior to the canonical analysis as compared to \cite{1}.

From a puristic point of view, the time gauge should not be used prior 
to the canonical analysis and it is one of the motivations of the present
paper to precisely do this. In order to add a new aspect to \cite{1} we 
work in terms of Weyl spinors rather than Dirac spinors which makes 
an extension of the standard model Lagrangian by neutrino mass terms 
(Dirac and Majorana) and corresponding mixing matrices (seesaw mechanism) 
motivated by the discovery of neutrino oscillations \cite{8} more convenient.
Another new aspect of the present analysis is that we maintain throughout the 
analysis canonical (anti-)brackets between the bosonic (fermionic) degrees 
of freedom, in particular the brackets between fermion and boson fields 
always vanish.
This somewhat changes the canonical analysis as compared to \cite{1} 
in the sense that with respect to those manifestly canonical brackets the 
frame boost generator of the Lorentz gauge symmetry is a second class constraint
with second class partner given by the time ``gauge'' (it should better be 
called time ``constraint'') while with respect to the non-canonical brackets 
of \cite{1} the boost generator is first class. Only after imposing the 
time gauge the corresponding Dirac brackets of \cite{1} become canonical and 
the boost generator necessarily second class. 

We insist on manifestly canonical 
brackets because the non-canonical brackets of \cite{1} are rather difficult 
if not impossible to quantise due to severe operator ordering and representation
theoretic problems. The second class character of the boost 
generator and time constraint then enforces them to be removed from the
theory prior to quantisation. We consider this as a rather clean approach 
to the problem of quantising GR in the presence of fermions with minimal 
modification of the standard model quantisation on flat spacetime with 
only bilinear fermionic terms appearing in the Hamiltonian and the remaining
generator of local frame rotations. Nevertheless, when solving the local 
rotation constraint for geometric degrees of freedom, expressions quartic 
in the fermions reappear in the Hamiltonian just as they do in QED when 
solving the Gauss constraint for the longitudinal part of the electric field.

Note that in this work we refrain from switching to a connection formulation
of GR in the spirit of \cite{5}. This could be easily done by simply using 
a canonical transformation on the purely geometrical phase space 
\cite{8a} induced by the purely spatial part of the spin connection after 
having solved the second class constraints. This then would result in the 
formulation \cite{4}. We are not aiming for a connection formulation because 
we have a reduced phase space quantisation in mind 
in which all constraints 
are solved classically, including the rotational part of the frame 
Lorentz symmetry which is much easier to perform in the tetrad formulation.  

The manifestly canonical brackets approach of this work can be easily 
generalised in several aspects. First we could 
generalise the geometric part of the action and include Holst terms 
\cite{9} or Nieh-Yan terms \cite{10} or more general terms \cite{11} 
that do not lead to Ostrogradski type of instabilities (ghosts) \cite{12}.
One can also generalise to higher dimension \cite{13} by simply using 
corresponding n-Beine and the corresponding representations of the 
Clifford algebra. We will not include those generalisations in the present 
article to keep the presentation as simple as possible and in order 
to use it concretely in the canonical quantisation of the 
minimally extended (by right chiral neutrinos) standard model including GR.\\
\\
The architecture of this article is as follows:\\
\\
In section \ref{s2} we introduce the notation and a substantial amount of 
background material in order to make the article self-contained and 
accessible to researchers from several communities.

In section \ref{s3} we perform the canonical analysis. Right from the beginning 
we deviate from \cite{1} by working with bosonic and fermionic variables 
variables which are such that the brackets between all these degrees of 
freedom assume the standard form that one is used to from the flat space 
situation, in particular, the brackets between degrees of freedom of 
different statistics vanish. The constraint analysis follows Dirac's algorithm
\cite{14} and unambiguously classifies the boost and rotation generators
of the local frame Lorentz gauge symmetry as second and first class 
constraints respectively. The second class partner is the time constraint
mentioned above. The remaining hypersurface deformation (spatial diffeomorphism 
and Hamiltonian) constraints are also first class.         
 
In section \ref{s4} we summarise and conclude.

\section{General relativistic fermions}
\label{s2}

This section fixes the notation and introduces a lot of background material 
which may be used as a reference to material which is otherwise scattered 
over dozens of references with notations and conventions which 
are tedious to translate into each other. We refrain from using a spinor 
index notation 
\cite{15}, \cite{16} which, while being elegant, has also confusing aspects.

\subsection{Globally hyperbolic spacetimes, spin structure}
\label{s2.1}

The spacetime manifold is denoted by $M$. Tensor indices referring to $M$ 
are denoted as $\mu,\nu,\rho,..=0,1,..,D$ if we work in $D$ spatial 
dimensions. All material that refers to fermions explicitly uses $D=3$ while 
the bosonic aspects literally generalise to any $D$ without any change. 

The spacetime is supposed to be equipped with a metric tensor field $g$ 
of Lorentzian signature $-1,+1,..,+1$. Furthermore $(M,g)$ is supposed to be
globally hyperbolic, that is, $M$ is diffeomorphic \cite{17} to a product 
$\mathbb{R}\times \sigma$ where $\sigma$ is a D manifold. 
Tensor indices that refer to $\sigma$ are denoted as $a,b,c,..=1,2,..,D$.
This in particular
means that $M$ carries a time orientation (smooth assignment of forward and
past lightcone at each point) and that it can be foliated into spacelike 
submanifolds $t\in \mathbb{R}\mapsto \Sigma_t$ with $\Sigma_t$ diffeomorphic 
to $\sigma$. One of the motivations for considering globally hyperbolic 
spacetimes is that they ensure well-posed initial value formulations \cite{15}. 

This is already sufficient structure in order to couple GR to the bosonic
fields of the standards model (Higgs, vector, gauge bosons). However, as 
far as fermions are concerned, one encounters the following obstacle:
The usual differential geometry of tensor fields concerns their 
transformation behaviour under spacetime diffeomorphisms, i.e. 
general coordinate transformations $X\mapsto \Phi(X)$ where $\Phi$ is a 
smooth bijection whose inverse is also smooth. These form a group under 
concatenation, the diffeomorphism group Diff$(M)$. The matrix 
$J(X):=\partial\Phi(X)/\partial X$ and its inverse and tensor products 
thereof defines the transformation behaviour of a tensor field of a certain 
type. A particular diffeomorphism for the case $M=\mathbb{R}^{D+1}$ is
$\Phi(X)=L\cdot X$ where $L$ is a Lorentz transformation and so we see that 
the diffeomorphisms are the appropriate generalisation of the Lorentz group
$O(1,D;\mathbb{R})$
in a general spacetime $M$. As $\Phi$ is quite general, $J(X)$ can take 
any value in $GL(D+1,\mathbb{R})$, the general linear group of real valued 
invertible matrices. Now one knows that spinors in flat space do not carry 
a representation of the (connected component of the identity of the)
Lorentz group but rather of its universal cover which 
is $SL(2,\mathbb{C})$. In other words, there is a covering map 
$L:\; SL(2,\mathbb{C})\to SO_0(1,3),\; A\mapsto L(A)$ which is two to one,
namely $L(A)=L(-A)$ and onto but otherwise is a tensor representation of 
$SL(2,\mathbb{C})$, i.e. $L(A)\cdot L(B)=L(A\cdot B)$. 

Thus, to generalise spinors to general spacetimes without introducing 
additional structure we need a spinorial representation of spacetime 
diffeomorphisms which reduces to the known $SL(2,\mathbb{C})$ represention
for the subgroup of Lorentz transformation diffeomorphisms. By continuity
that spinorial representation must be also multi-valued but $GL(4,\mathbb{R})$
is known to have no multi-valued representations (although its subgroup
$SO(1,3;\mathbb{R})$ does) \cite{18}. Apart from this topological argument
one notices that while $SL(2,\mathbb{C}$ and $SO(1,3;\mathbb{R})$ are both 
real six dimensional, the maximal dimensional group with a two-dimensional 
Weyl Spinor representation is $GL(2,\mathbb{C})$ which is real eight 
dimensional while $GL(4,\mathbb{R})$ is real sixteen dimensional. Thus,
this approach to spinors in spacetime cannot work. 

Instead, in a general spacetime one considers spinors as spacetime scalars 
while still carrying a representation of $SL(2,\mathbb{C})$. However, this
$SL(2,\mathbb{C})$ has nothing to do with Diff$(M)$ but rather plays a role 
similar to the local gauge group $U(2)\times SU(3)$ of the standard model. 
In order to generalise the left chiral Weyl equation $\tilde{\sigma}^I\; \partial_I\psi=0$
with $X^I,\;I=0,1,2,3$ Cartesian coordinates on Minkowski space and 
$\tilde{\sigma}^0=1_2$ the unit 2x2 matrix and $\tilde{\sigma}^j=\sigma_j,\;
j=1,2,3$ the Pauli matrices one introduces a tetrad field i.e. four vector 
fields $e^\mu_I$ and writes instead 
$e^\mu_I\; \tilde{\sigma}^I \nabla_\mu \psi=0$ where $\nabla_\mu$ is an
$SL(2,\mathbb{C})$ covariant differential, for instance the one induced 
by the spin connection $\Gamma$ of $e$, see below. In flat space 
$e^\mu_I=\delta^\mu_I$ and $\nabla_\mu=\partial_\mu$ so that we are 
back to the standard Weyl equation. In general spacetime
the tetrad absorbs both the diffeomorphism matrix $J(X)$ coming from the 
derivative of 
$\psi$ and the $A\in SL(2,C)$ due to the properties of the soldering form 
$\tilde{\sigma}^I$ namely $A^\dagger\; \tilde{\sigma}^I\; A=[L(A)]^I_J\; 
\tilde{\sigma}^J$ which also defines the covering map $A\mapsto L(A)$. 
In flat spacetime the matrix $J$ is chosen to coincide 
with $L(A)^{-1}$. Thus in both cases the Weyl equation is covariant: In general 
spacetimes under independent local $SL(2,\mathbb{C})$ transformations and 
diffeomorphisms and in flat spacetimes under global $SL(2,\mathbb{C})$ 
transformations 
which are chosen to act simultaneously on the spinor index and the coordinate
dependence of the spinor field.

In order to formulate spinors on general globally hyperbolic 
spacetimes we thus need to be able 
to define a principal $SL(2,\mathbb{C})$ bundle on $M$. If we are just given 
$(M,g)$ then by elementary linear algebra 
we can always find a co-tetrad $e_\mu^I$ such that 
\be \label{2.1}
g_{\mu\nu}=\eta_{IJ}\; e^I_\mu\; e^J_\nu
\ee
where $I,J,K,..=0,1,..,D$ and $\eta$ is the flat Minkowski metric
diag$(-1,+1,..,+1)$ with inverse $\eta^{IK}\;\eta_{KJ}=\delta^I_J$ 
and $e^I_\mu$ is unique up to local $O(1,D;\mathbb{R})$ 
transformations. Since $M$ is a manifold which in general requires more than 
chart to be defined, the definition \ref{2.1} at points covered by two charts 
will therefore differ in general by a local $O(1,D;\mathbb{R})$ 
transformation. Only if that transformation can be chosen in 
$SO_0(1,3;\mathbb{R})$ do we have a chance to construct an associated 
covering map for $SL(2,\mathbb{C})$. That means that the frame $e_\mu^I$ 
defines a nowhere vanishing $D+1$ form $e^0 \wedge ..\wedge e^D$ and thus
$M$ must be orientable. As it is time orientable by global hyperbolicity, also
$\sigma$ is orientable. Finally, in order to consistently assign 
$SL(2,\mathbb{C})$ transformations over the different charts of $M$ whose 
image under the covering map yields the corresponding proper orthochronous 
Lorentz transformations means to consistently resolve the sign ambiguity 
$L(A)=L(-A)$ over the various charts. When this is possible, $M$ is said to 
carry a spin structure \cite{19}. This can be generalised to any $D$ and 
signature.

In what follows we assume that $(M,g)$ carries a spin structure or 
equivalently that we are given a principal $SL(2,\mathbb{C})$ bundle over 
$M$ \cite{20}.

\subsection{Levi-Civita and spin connection}
\label{s2.2}

A tensor field of density weight $w$ and type $A,B$ transforms under spacetime 
diffeomorphisms as 
\be \label{2.2}
[T^\Phi]^{\mu_1..\mu_A}\;_{\nu_1..\nu_B}(X)
=|\det(J(X))|^w\;\;\prod_{k=1}^A\; ([J(X)]^{-1})^{\mu_k}_{\rho_k}\;\;
\prod_{l=1}^B\; (J(X))^{\rho_l}_{\nu_l}\;\;
\;\;
T^{\rho_1..\rho_A}\;_{\sigma_1..\sigma_B}(\Phi(X))
\ee
The metric compatible, torsion free covariant derivative $\nabla_\rho$ acts 
on tensor fields of type $(w,A,B)$ by mapping it to a tensor field of type
$(w,A,B+1)$ by 
\be \label{2.3}
[\nabla T]^{\mu ..}_{\rho\nu..}:=\nabla_\rho \; T^{\mu..}_{\nu..}
=[\partial_\rho+w \Gamma^\sigma_{\rho\sigma}]\;T^{\mu..}_{\nu..}
+\Gamma^\mu_{\rho\sigma}\; T^{\sigma..}_{\nu..} +..
-\Gamma^\sigma_{\rho\nu}\; T^{\mu..}_{\sigma..} - ..
\ee
where 
\be \label{2.4}
\Gamma^\mu_{\nu\rho}=g^{\mu\sigma}\; \Gamma_{\sigma\nu\rho},\;\;
2\Gamma_{\mu\nu\rho}=
g_{\mu\nu,\rho}+g_{\mu\rho,\nu}-g_{\nu\rho,\mu}
\ee
is the unique solution of $\nabla_\rho g_{\nu\rho}=0$ and 
$[\nabla_\mu,\nabla_\nu] S=0$ where $S$ is a scalar ($w=A=B=0$) and the metric 
has the values $w=A=0,B=2$. The tensor field $g^{\mu\nu}$ is the inverse 
metric $g^{\mu\rho}\;g_{\rho\nu}=\delta^\mu_\nu$. The so-called Christoffel
symbols (\ref{2.4}) define the purely tensorial Levi-Civita connection. 
As every derivative, $\nabla$ obeys the Leibniz rule and commutes with tensor 
contraction.

As demonstrated in the previous subsection, a common strategy to incorporate
non-tensorial (i.e. not bosonic) fields into General Relativity is to 
introduce co-tetrad fields $e_\mu^I$ which are related to the metric 
(\ref{2.1}) in a natural way. These carry a new kind of indices 
$I,J,K,..=0,1,..,D$ which by 
(\ref{2.1}) is associated with the defining representation of 
the connected component of the identity $SO_0(1,D;\mathbb{R})$
of the Lorentz group $O(1,D;\mathbb{R})$ which is defined by the relation
\be \label{2.5}
L^I\;_J\; \eta_{IK}\; L^K\;_L=\eta_{JL}\;\;\Leftrightarrow\;\;
[L^{-1}]^I\;_J=L_J\;^I:=\eta_{JK}\;\eta^{IL}\; L^K\;_L
\ee
Here and in what follows the Lorentz indices are moved with $\eta,\eta^{-1}$ 
while 
spacetime tensor indices are moved with $g,g^{-1}$.

The existence of fields such as $\eta_{IJ}$ or $e_\mu^I$ and its inverse 
defined by the relations 
\be \label{2.6}
e^\mu_I\; e_\mu^J=\delta_I^J,\;\;  
e^\mu_I\; e_\nu^I=\delta^\mu_\nu\
\ee
makes it necessary to extend the covariant derivative to such fields with mixed 
types of indices, i.e. one introduces a Lorentz connection defined 
by 
\be \label{2.7}
\nabla_\mu T^{\nu\;I}_{\rho\;J}:=
\nabla'_\mu T^{\nu\;I}_{\rho\;J}
+\Gamma_\mu\;^I\;_K\; T^{\nu\;K}_{\rho\;_J} 
+\Gamma_\mu\;_J\;^K\; T^{\nu\;K}_{\rho\;_J}
\ee
where $\nabla'$ acts only on the tensorial structure and coincides there with 
(\ref{2.3}). Equation (\ref{2.7}) extends to more general mixed tensor fields 
in the obvious way. 

A natural extension $\nabla$ compatible with $\nabla g=0$, the Leibniz rule 
and Lorentz index contraction defines the 
so called spin connection $\nabla e=0$, explicitly
\be \label{2.8}
\nabla_\mu e_\nu^I=\partial_\mu\; e_\nu^I-\Gamma^\rho_{\mu\nu}\; e_\rho^I
+\Gamma_\mu\;^I\;_J\;e_\nu^J=0
\ee
which in particular implies 
\be \label{2.9}
\nabla_\mu \eta^{IJ}=
\nabla_\mu (g^{\nu\rho}\; 
e_\nu^I\; e_\nu^J)=0=2\Gamma_\mu^{(IJ)}
\ee
where $2\;T^{(IJ)}=T^{IJ}+T^{JI},\; 
(2\;T^{[IJ]}=T^{IJ}-T^{JI})$ denotes the (ant-i)symmetrisation of a bi-tensor.
This means that $\Gamma_\mu\;^{IJ}$ is skew in the Lorentz indices, hence 
we have the identity 
\be \label{2.10}
\Gamma_\mu\;^{IJ}=  \frac{1}{2}
\Gamma_\mu\;^{KL} (\tau^d_{KL})^{IJ},\;
(\tau^d)_{KL}^{IJ}:=2\delta_{[K}^I\;\delta_{L]}^J
\ee
The matrices $\tau^d_{KL}=-\tau^d_{LK}$ represent the Lie algebra of the 
Lorentz group 
\be \label{2.11}
[\tau^d_{IJ},\tau^d_{KL}]=4\; \eta_{[K[J} \tau^d_{I]L]}  
\ee
in the so-called defining representation (hence the superscript ``d'')
as one can explicitly check which means that the spin connection itself is a 
Lorentz Lie algebra valued one form which transforms naturally in the adjoint 
representation of the Lorentz group. 

This can be checked explicitly:
Let $\Gamma[e]_\mu^{IJ}$ be the solution of (\ref{2.8}). It is actually 
non-trivial that there exists a solution at all: Equations (\ref{2.8}) 
provide $(D+1)^3$ conditions while the spin connection has only 
$D(D+1)^2/2$ independent components, see below, where we show that there 
exists a unique solution. Let $e(L)_\mu^I:=L^I\;_J\; e_\mu^J$ be the co-tetrad 
transformed by the Lorentz transformation. Then by definition and using 
that $g$ is Lorentz invariant 
\be \label{2.12}
0=
L^I\;_{J,\mu} e_\nu^J+L^I\;_{J}[\nabla'_\mu e_\nu^J]
+\Gamma[e(L)]_\mu\;^{IK}\;L_{KJ}\; e_\nu^J 
=L^I\;_{J,\mu} e_\nu^J-L^I\;_{J}\; \Gamma[e]_\mu^{JK}\; e_\nu^L
+\Gamma[e(L)]_\mu\;^{IK}\;L_{KJ}\; e_\nu^J 
\ee
i.e. (remember $[L^{-1}]^I\;_J=L_J\;^I$) 
\be \label{2.13}
\Gamma[e(L)]_\mu^{IJ}=-L^I\;_{K,\mu}\; L^{JK}+L^I\;_K \; 
\Gamma[e]_\mu\;^{KL} \; L_L\;^J
\ee

The reason why (\ref{2.8}) can actually be solved is that it is equivalent to 
the two sets of equations 
\be \label{2.14}
\Gamma_\mu\;^{IJ}=-e^{\nu [I}\; \nabla'_\mu e_\nu^{J]},\;\;
0=e^{\nu (I}\; \nabla'_\mu e_\nu^{J)},\;\;
\ee
and the second set of $(D+2)(D+1)^2/2$ equations is indeed an identity 
that already follows from (\ref{2.4}) using 
$g_{\mu\nu,\rho}=2\; \eta_{IJ}\;e^I_{(\mu}\; e^J_{\nu),\rho}$ and the 
relations $e^\mu_I=g^{\mu\nu}\eta_{IJ} e_\nu^J$. 
We find explicitly
\be \label{2.15}
\Gamma_\mu\;^{IJ}=
e^{\nu I}\;(\partial_{[\mu} \; e_{\nu]}^J)
-e^{\nu J}\;(\partial_{[\mu} \; e_{\nu]}^I)
-e^{\nu I}\; e^{\rho J}\;(\partial_{[\nu} \; e_{\rho]}^K)\;e_\mu^K
\ee
which shows that the spin connection is entirely determined by the exterior 
derivatives $de^I$. Namely (\ref{2.16}) is equivalent to the condition of 
the vanishing of the torsion 2-form
\be \label{2.16}
T^I:=de^I+\Gamma^I\;_J \; \wedge\; e^J=0
\ee
as one may explicitly check.

The relation between the curvature of $\Gamma^\mu_{\nu\rho}$ and the 
curvature of $\Gamma_\mu^{IJ}$ follows from the definition of the Riemann 
tensor of $g$ and (\ref{2.8})
\ba \label{2.17}
&&R_{\mu\nu\rho}\;^\sigma\; e_\sigma^I
:=2\; \nabla'_{[\mu}\nabla'_{\nu]} \; e_\rho^I
=-2\; \nabla'_{[\mu}(\Gamma_{\nu]}\;^{IJ} \; e_{\rho J})
=-2\;(\partial_{[\mu}\Gamma_{\nu]}\;^{IJ}) \; e_{\rho J})
\nonumber\\
&& -2 \Gamma_{[\nu}\;^{IJ} \; (\nabla'_{\mu]}\;e_{\rho J})
=-2[\partial_{[\mu}\Gamma_{\nu]}\;^{IJ}
+\Gamma_{[\mu}\;^{IK}\;\Gamma_{\nu]}\;_K\;^J\;e_\rho^J
=:F_{\mu\nu}\;^{IJ}\;e_{\rho J}
\ea
that is 
\be \label{2.18}
F_{\mu\nu}\;^{IJ}=R_{\mu\nu\rho\sigma}\; e^{\rho I}\;e^{\sigma J}
\ee
This implies that the Ricci tensor, Ricci scalar and determinant of the 
metric can be easily written in terms of the co-tetrad
\be \label{2.19}
R_{\mu\nu}=R_{\mu\rho\nu\sigma}\; g^{\rho\sigma}=F_{\mu\rho}\;^{IJ}\;
e_{\nu I}\; e^\rho_ J,\; R=R_{\mu\nu} g^{\mu\nu}=F_{\mu\nu}\;^{IJ}\; 
e^\mu_I e^\nu_J,\; \sqrt{-\det(g)}=\det(e)
\ee
which is why the Einstein-Hilbert Lagrangian $\sqrt{-\det(g)} R$ can be 
written effortlessly entirely in terms of the tetrad. Note that we used the 
fact that $M$ is orientable so that $\det(e):=\det(\{e_\mu^I\})>0$ everywhere.

In that sense the tetrad formulation is the minimal extension of the
Einstein-Hilbert metric formulation which is required purely because of the 
presence of fermionic matter. Indeed, all bosonic fields just couple to the 
metric rather than the tetrad and a tetrad formulation would be entirely 
redundant if fermions were absent.

\subsection{Finite dimensional representations of $SL(2,\mathbb{C})$}
\label{s2.3}

Given a spin structure, that is a principal $SL(2,\mathbb{C})$ bundle 
with connection $A$, the frame fields $e_\mu^I$ are nothing but 
sections in a vector bundle associated to it via a certain representation 
of $SL(2,\mathbb{C})$. To describe it we recall some well known 
facts from the representation theory of $SL(2,\mathbb{C})$. 

As $SL(2,\mathbb{C})$ is the universal covering group of 
$SO_0(1,3;\mathbb{R})$, their Lie algebras $sl(2,\mathbb{C})$ and 
$so(1,3;\mathbb{R})$ are isomorphic. A convenient 
basis of $so(1,3;\mathbb{R})$ are boost and rotation generators 
which in the defining representation 
are given by (see (\ref{2.10}), (\ref{2.11})  
\be \label{2.20}
B^d_j:=\;\tau^d_{0j},\; R^d_j:=\;\frac{1}{2}\epsilon_{kjl}\; \delta^{km}\; 
\delta^{ln}\; \tau^d_{mn}
\ee
with $j,k,l,..=1,2,3$. These obey 
\be \label{2.21a}
[B^d_j,B^d_k]=-\epsilon_{jkl}\; \delta^{lm}\; R^d_m,\;\;
[R^d_j,B^d_k]=\epsilon_{jkl}\; \delta^{lm}\; B^d_m,\;\;
[R^d_j,R^d_k]=\epsilon_{jkl}\; \delta^{lm}\; R^d_m,\;\;
\ee
and can serve as the defining relations for the abstract Lie algebra 
$sl(2,\mathbb{C})$, that is, the abstract Lie algebra $sl(2,\mathbb{C})$ is 
spanned by generators $B_j,R_j$ obeying
\be \label{2.21}
[B_j,B_k]=-\epsilon_{jkl}\; \delta^{lm}\; R_m,\;\;
[R_j,B_k]=\epsilon_{jkl}\; \delta^{lm}\; B_m,\;\;
[R_j,R_k]=\epsilon_{jkl}\; \delta^{lm}\; R_m,\;\;
\ee
Next it follows from 
(\ref{2.21}) that 
\be \label{2.22}
[R^\pm_j,R^\pm_k]=\epsilon_{jkl}\;\delta^{lm}\; R^\pm_l,\; 
[R^\pm_j,R^\mp_k]=0,\;R_j^\pm=\frac{1}{2}[R_j\mp i\; B_j]
\ee
that is, the abstract $R^\pm_j$ span (over the reals) 
a direct sum of $su(2)$ Lie algebras. 
These exponentiate to direct products of copies of SU(2) whose irreducible 
representations are tensor products of SU(2) representations. The latter are 
completely classified in terms of spin quantum numbers $s,s'$ taking 
values in the half integers. This means that if the abstract Lie algebra 
element of $sl(2,\mathbb{C})$ is given by 
\be \label{2.23}
l:=\alpha^j\; R_j+\beta^j\;B_j=\alpha^j_+ \;R^+_j+\alpha^j_- \;R^-_j,\;\;
\alpha^j_\pm=\alpha^j\pm i \beta^j
\ee
in the representation $\rho_{s,s'}$ the group element 
$g=\exp(l)$ is represented as 
\be \label{2.24}
\rho_{s,s'}(g)=
\rho_s(\exp(\alpha^j_+\;\tau_j))\otimes   
\rho_{s'}(\exp(\alpha^j_-\;\tau_j)),\;\;   \tau_j:=-\frac{i}{2}\sigma_j
\ee 
where $\sigma_j,\;j=1,2,3$ denote the Pauli matrices. Here $\rho_s(u)$ 
denotes the spin $s$ representation of the $SU(2)$ valued 2x2 matrix 
$u=\exp(z^j \tau_j),\; z^j\in \mathbb{R}$ which is the $2s$ fold totally 
symmetrised tensor product of the $u$ acting on the representation space 
$V_s$ of totally symmetrised spinors of rank $2s$ 
which is therefore analytic in $z^j$ 
and thus can be analytically extended as in (\ref{2.24}). 

We see that the finite dimensional representations of $SL(2,\mathbb{C})$
can be obtained as completely symmetrised tensor products of two 
{\it fundamental representations} $\rho_L:=\rho_{1/2,0}$ and 
$\rho_R:=\rho_{0,1/2}$ called 
the {\it left and right chiral representations} respectively. 
We denote the corresponding representation space by $V_{s,s'}:=V_s\otimes 
V_{s'}$. Expanding
these close to the identity we read off the corresponding 2-dimensional 
representations of $sl(2,\mathbb{C})$ i.e. 
\be \label{2.25}
\rho_{L/R}(g)=1_2+\alpha^j\; R^{L/R}_j+\beta^j\; B^{R/L}_j + ...\;\;
\Rightarrow\;\;  
B_j^L:=i\tau_j,\; 
R_j^L:=\tau_j;\;\;\;\;
B_j^R:=-i\tau_j,\; 
R_j^R:=\tau_j
\ee
which are quickly verified to represent (\ref{2.21}).

\subsection{Soldering forms and the relation between representations 
of Lorentz group and $SL(2,\mathbb{C})$} 
\label{s2.4}

We follow the usual notation and denote the $SL(2,\mathbb{C})$ element 
parametrised by angle $\vec{\alpha}$ and rapidity $\vec{\beta}$ by 
\be \label{2.26}
A:=\exp([\alpha^j+i\beta^j]\tau_j),\;\Rightarrow\;\;
\exp([\alpha^j-i\beta^j]\tau_j)=[[A^\ast]^T]^{-1}
\ee
Then $\rho_{s,s'}(A)=\rho_s(A)\otimes \rho_{s'}([[A^\ast]^T]^{-1})$

To relate $A$ to the Lorentz transformation $L(A)\in SO_0(1,3;\mathbb{R})$ 
also parametrised by 
$\vec{\alpha},\vec{\beta}$ we introduce the {\it soldering forms} 
\be \label{2.27}
\tilde{\sigma}^0:=1_2,\; \tilde{\sigma}^j:=\sigma_j,\;
\underset{\sim}{\sigma}_I:=
\tilde{\sigma}^I
\ee
and note that due to $\det(A)=1$ we have have for any real valued 
4-co-vector $V_I$
\be \label{2.28}
\det(A^\dagger\; [V_I\tilde{\sigma}^I]\; A)=  
\det(V_I\tilde{\sigma}^I)=-\eta^{IJ} V_I\; V_J
\ee
Since $V_I \tilde{\sigma}^I$ is Hermitian and the $\tilde{\sigma}^I$ form a 
basis of Hermitian matrices we must have an expansion
\be \label{2.29}
A^\dagger\; \tilde{\sigma}^I\; A \; V_I =: [L(A)]^J\;_I\; V_J\; 
\tilde{\sigma}^I
\ee
and due to (\ref{2.28}) $L(A)$ must be a Lorentz transformation. It can be 
explicitly calculated 
\be \label{2.30}
[L(A)]^I\;_J:={\rm Tr}(A^\dagger \; \tilde{\sigma}^I \; A\; 
\underset{\sim}{\sigma}_J)
\ee
where we used using {\it Fierz completeness relation}
\be \label{2.31}
M=\frac{1}{2}[{\rm Tr}(M)+\delta^{jk}\;{\rm Tr}(M\sigma_j)\sigma_k]
\ee
in the space of complex valued 2x2 matrices. The relation (\ref{2.30}) is the 
searched for covering map $SL(2,\mathbb{C})\to SO_0(1,3;\mathbb{R})$, in 
particular $L(A)=L(-A)$ is two to one and we see that the defining 
representation of $SO_0(1,3;\mathbb{R})$ is equivalent to the representation
$\rho_{1/2,1/2}$ of $SL(2,\mathbb{C})$.

\subsection{$SL(2,\mathbb{C})$ invariant expressions, chirality conjugates,
charge conjugates, anti-particles, Majorana particles}
\label{s2.5}

The relation (\ref{2.30}) enables us to construct $SL(2,\mathbb{C})$ invariant 
objects as follows. Suppose that $\psi,\psi'$ are left chiral {\it Weyl spinors} 
(i.e. elements of $V_{1/2,0}$)
and $e_I$ 
a covector, that is, under $SL(2,\mathbb{C})$ these transform according to 
their respective representations 
$\psi\mapsto A\cdot \psi,\; \psi'\mapsto A\cdot \psi',\; 
e_I\mapsto [L(A)]_I\;^J\; e_J$ then 
\be \label{2.32}
e_I \; [\psi']^\dagger \;\tilde{\sigma}^I\; \psi
\ee
is $SL(2,\mathbb{C})$ invariant using left chiral Weyl spinors only and real valued 
when $\psi=\psi'$.

Next, let $\chi$ be a right chiral {\it Weyl spinor} 
(i.e. an element of $V_{0,1/2}$),
$\psi$ a left chiral Weyl spinor as before 
and define the anti-linear {\it chiral conjugation} map
\be \label{2.33}
\psi^c:=\epsilon\;\psi^\ast,\;\;
\chi^c:=-\epsilon\;\chi^\ast,\;\;\epsilon:=i\sigma_2=-\epsilon^T=
\epsilon^\ast=-\epsilon^{-1}
\ee
the so-called spinor metric. Then due to unimodularity 
\be \label{2.34}
A^T\; \epsilon \; A=\det(A)\; \epsilon=\epsilon \;\;
\Rightarrow\;\; \epsilon\; A\; \epsilon^{-1}=[A^T]^{-1}
\ee
we see that $\psi^c\in V_{0,1/2},\; \chi^c\in V_{1/2,0},\;(\psi^c)^c=\psi,\;
(\chi^c)^c=\chi$ i.e. the chiral conjugation map swaps chiralities and is 
indempotent. 

To construct an $SL(2,\mathbb{C})$ invariant expression using right chiral 
spinors only is thus quite simple given (\ref{2.32}), we just have to replace 
$\psi,\psi'$ by $\chi^C,(\chi')^C$ in (\ref{2.32}) and take its complex 
conjugate. Using the identity 
\be \label{2.35}
\epsilon^{-1}\; [\tilde{\sigma}^I]^T\;\epsilon^{-1}=-\underset{\sim}{\sigma}^I
\ee
this substitution results in the invariant expression
\be \label{2.36}
([\chi^c]^\dagger \tilde{\sigma}^I [\chi']^c)^\ast
=-e_I\; \chi^\dagger\; \underset{\sim}{\sigma}^I \chi'
\ee

If one wants to construct invariant 
mass terms, which do not involve the co-vector $e_I$ one has two options. 
Either one uses a pair consisting of a left and right chiral spinor 
respectively   
\be \label{2.37}
\chi^\dagger \psi,\;
\psi^\dagger \chi,\;
\ee
which contributes to a so-called {\it Dirac mass term} and relies on 
$[[A^\dagger]^{-1}]^\dagger A=1_2$ or one uses one chirality only and 
considers 
\be \label{2.38}
\psi^T\epsilon \psi=-[\psi^c]^\dagger \psi,\;  
\chi^T\epsilon \chi=[\chi^c]^\dagger \chi,\;  
\ee
which contributes to a so-called {\it Majorana mass term} and relies
on unimodularity $A^T \epsilon A=\epsilon$. Note that (\ref{2.38}) 
is non-vanishing only for Fermi statistic. 

This terminology is justified as follows: Out of a left and right chiral 
spinor we can construct a {\it Dirac bi-spinor} $\Psi=\psi\oplus \chi$ which 
transforms in the reducible representation $\rho_{1/2,0}\oplus \rho_{0,1/2}$.
We call $\Psi^C:=\chi^c\oplus \psi^c$ its {\it charge conjugate} 
or {\it anti-bi-spinor}. Again we have idempotency $(\Psi^C)^C=\Psi$.
A {\it Majorana bi-spinor} is its own charge conjugate, i.e. it equals its 
anti-bi-spinor $\Psi=\Psi^C$. Thus, the Majorana quality is strictly reserved
for bi-spinors, because chirality conjugation of Weyl spinors such as 
$\psi$ or $\chi$ flips chirality. Thus, if one associates to the neutrino 
only one (namely left) 
chirality $\psi$ and integrates its Weyl spinor into a bi-spinor as
$\Psi=\psi\oplus 0$  
as it was believed to be the case before the discovery of 
neutrino oscillations, then it is impossible for it to be its own charge 
conjugate $\Psi^C=0\oplus \psi^c$, hence the anti-neutrino and neutrino 
are distinct and the anti-neutrino only has right chirality. With the 
discovery of neutrino masses it becomes necessary to consider the possibility
that the neutrino also has a right chiral component $\chi$ and now its 
bi-spinor $\Psi=\psi\oplus \chi$ could be of Majorana type, that is, 
$\chi=\psi^c$.

\subsection{General relativistic spinor calculus, 
Dirac matrices, Clifford algebras}
\label{s2.6}

The $SL(2,\mathbb{C})$ invariant expressions constructed so far do not involve 
derivatives and thus do not display any dynamics. To construct invariant 
expressions involving derivatives we use again the fact that the 
chiral fields $\psi,\chi$ simply belong to a vector bundle associated to 
the principal $SL(2,\mathbb{C})$ bundle under the representations 
$\rho_{1/2,0}$ and $\rho_{0,1/2}$ respectively. Thus by general fibre bundle 
theory, the covariant differential extends to spinor fields as 
\be \label{2.39}
\nabla_\mu \psi:=[\partial_\mu+\frac{1}{2}\Gamma_\mu^{IJ} \; 
\tau^L_{IJ}]\psi,\;\;
\nabla_\mu \chi:=[\partial_\mu+\frac{1}{2}\Gamma_\mu^{IJ} \; 
\tau^R_{IJ}]\chi,\;\;
\ee
i.e. under $e_\mu^I \mapsto [L(A)]^I\;_J e_\mu^J,\; \psi\mapsto A\psi,\;
\chi \mapsto [A^\dagger]^{-1} \eta$ we obtain the covariant behaviour
$\nabla_\mu \psi\mapsto A\nabla_\mu \psi,\;   
\nabla_\mu \chi\mapsto [A^\dagger]^{-1}\nabla_\mu \chi$. 
Here (see (\ref{2.25})) 
\be \label{2.40}
\tau^L_{0j}=-\tau^R_j=i\tau_j,\; 
\tau^L_{jk}=\tau^R_{jk}=\epsilon_{jlk}\delta^{lm}\; \tau_m,\; 
\tau_j=-i\frac{1}{2}\sigma_j
\ee
It is quite instructive to verify this directly. Combining 
(\ref{2.13}), (\ref{2.30}), (\ref{2.31}) and using 
${\rm Tr}(A^{-1}\partial_\mu A)=0$ we first verify 
\be \label{2.41}
\frac{1}{2}\; [L(A)]^I\;_{K,\mu}\; [L(A)^{-1}]^{KJ}\; \tau^L_{IJ}
=A_{,\mu}\; A^{-1}
\ee
Next we expand with $L=L(A)$
\be \label{2.42}
L^I\;_K\; \Gamma_\mu\;^{KL}\; [L^{-1}]^{LJ}\; \tau^L_{IJ}/2
=\frac{1}{2}(2i L^0_I\;L_J-[L_I,L_J])\;\Gamma_\mu\;^{IJ}
\ee
where
\be \label{2.43}
L_I:=L^j\;_I\; \tau_j=-\frac{1}{2}[A\underset{\sim}{\sigma}_I A^\dagger
-L^0\;_I\; 1_2]
\ee
Reinserting, the coefficient of $\Gamma_\mu^{0j},\; 
\Gamma_\mu^j:=\epsilon_{kjl} \Gamma^{kl}/2$ in 
(\ref{2.42}) is
given respectively by 
\be \label{2.44}
i \; A\; \tau_j\; A^{-1},\;\; A\; \tau_j\; A^{-1},\;\;
\ee
and 
\be \label{2.45}
\Gamma_\mu\;^{IJ}\; \frac{\tau^L_{IJ}}{2}
=[\Gamma_\mu^j+i\Gamma_\mu^{0j}]\; \tau_j
=\tau_j\;
(-\epsilon^{0j}\;_{KL}+i\delta^0_{[K} \delta^j_{L]})\Gamma_\mu\;^{KL}
\ee
with the sign convention
\be \label{2.46}
\Gamma_\mu^j:=\epsilon_{kjl} \Gamma^{kl}/2, \; \epsilon^{0123}:=1
\ee
and all other index positions are obtained by moving them with the Minkowski
metric. 
Accordingly, the left chiral spinor connection 
\be \label{2.47}
\Gamma^{(L)}_\mu=[\Gamma_\mu^j + i\; \Gamma_\mu^{0j}]\tau_j
\ee
transforms as 
\be \label{2.48}
-A_{,\mu} \; A^{-1}+A\; \Gamma^{(L)}_\mu\;A^{-1}
\ee
as desired. Therefore 
\be \label{2.49}
[\nabla^{(L)}_\mu \psi]^c=[\partial_\mu+\epsilon [\Gamma^{(L)}_\mu]^\ast 
\epsilon^{-1}]\;\psi^c=:  
[\partial_\mu+\Gamma^{(R)}_\mu]\psi^c
\ee
and using 
\be \label{2.50}
\epsilon \tau_j^\ast \epsilon^{-1}=\tau_j
\ee
gives indeed
the right chiral spinor connection 
\be \label{2.51}
\Gamma^{(R)}_\mu=[\Gamma_\mu^j - i\; \Gamma_\mu^{0j}]\tau_j
\ee
which transforms as 
\be \label{2.52}
-B_{,\mu} \; B^{-1}+B\; \Gamma^{(L)}_\mu\;B^{-1},\;B:=[A^\dagger]^{-1}=
\epsilon\; A^\ast\;\epsilon^{-1}
\ee

We define the dual of an anti-symnmetric tensor by 
\be \label{2.53}
[\ast T]^{IJ}:=\frac{1}{2}\; \epsilon^{IJ}\;_{KL}\; T^{KL}
\ee
We have $\ast\ast T=-T$ because numerically 
$\epsilon^{IJKL}=-\epsilon_{IJKL}$ if indices are moved with the Minkowski
metric. Thus eigentensors under the duality transformation have eigenvalues
$\pm i$ respectively.
We call a tensor self-dual or anti-self-dual respectively iff 
$\ast T=i T$ or
$\ast T=-i T$ respectively. We can decompose any skew tensor into the 
(anti-)self-dual pieces $T=T_+ + T_-$ with 
\be \label{2.54}
T_\pm=\frac{1}{2}[T  \mp\; i \ast T]
\ee
It follows that 
\be \label{2.55}
\Gamma^{(L)}_\mu=\Gamma_{\mu,-}^{0j}\;\sigma_j,\;  
\Gamma^{(R)}_\mu=\Gamma_{\mu,+}^{0j}\;\sigma_j,\;  
\ee
i.e. the left/right chiral spinor connection is essentially given by the 
anti-self-dual/self-dual part of the spin connection.

We are now ready to construct $SL(2,\mathbb{C})$ invariant building blocks 
involving spinor field derivatives. If we want to use only left invariant 
or right invariant Weyl spinor fields we may independently use 
\be \label{2.58}
e^\mu_I\; \psi^\dagger\;\tilde{\sigma}^I\;\nabla^{(L)}_\mu \psi,\;   
e^\mu_I\; \chi^\dagger\;\underset{\sim}{\sigma}^I\;\nabla^{(R)}_\mu \chi,\;   
\ee
Note that 
\be \label{2.59}
\tilde{\sigma}^I\;\underset{\sim}{\sigma}^J
+\underset{\sim}{\sigma}^J\;tilde{\sigma}^I=2\eta^{IJ}\;1_2
\ee
which is not quite a Clifford algebra relation because 
$\underset{\sim}{\sigma}^I\not=\tilde{\sigma}^I$. We thus introduce 
the Dirac matrices in the chiral (or Weyl) representation 
\be \label{2.60}
\gamma^I:=\left( \begin{array}{cc}
0 & \underset{\sim}{\sigma}^I \\
\tilde{\sigma}^I & 0 
\end{array} \right) \;\; \Rightarrow\;\; 
[\gamma^I \gamma^J+\gamma^J \gamma^I]=2\eta^{IJ}\; 1_4
\ee  
Then the difference of the two terms in (\ref{2.58}) can be written in terms of 
the bi-spinor $\Psi=\psi\oplus \chi$
\be \label{2.61}
\overline{\Psi}\slashed{\nabla}\Psi, \; 
\overline{\Psi}=\Psi^\dagger \gamma^0,\; 
\slashed{\nabla}=e^\mu_I\; \gamma^I\; 
(\nabla^{(L)}_\mu\oplus \nabla^{(R)}_\mu)
\ee
and it is not difficult to check that 
\be \label{2.62}
\frac{1}{8}\; \Gamma_{\mu IJ}\; [\gamma^I,\gamma^J]=
(\Gamma^{(L)}_\mu\oplus \Gamma^{(R)}_\mu)
\ee
Accordingly one can also write all building blocks in terms of bi-spinors 
if one introduces in addition the chiral projections 
\be \label{2.63}
P_{L/R}=\frac{1}{2}[1_4\pm \gamma^5],\; \gamma^5:=i\gamma^0\gamma^1
\gamma^2\gamma^3,\; P_L\Psi=\psi\oplus 0,\; P_R\Psi=0\oplus \chi
\ee
However, in view of the heavily chiral nature of the standard model we 
prefer the Weyl spinor notation which requires less notation.

\section{Canonical Analysis of tetrad gravity with fermionic matter}
\label{s3}

This section is the heart of the present paper. We 
adapt the the so-called ADM 3+1 split to the tetrad formulation and then 
we start the canonical constraint analysis. Due to the closeness
of the tetrad formulation to the metric formulation we can conveniently
build on substantial prior knowledge such as the Gauss-Codazzi relations 
which are standard in the GR literature \cite{15}.

\subsection{General relativistic fermionic standard model Lagrangian and 
canonical treatment of fermions}
\label{s3.1} 

The starting point is the Lagrangian
\ba \label{3.1}
L &=&  L_G + L_F
\nonumber\\
L_G[e] &=& \det(e)\; F[e]_{\mu\nu}\;^{IJ}\;\;e^\mu_I\;e^\nu_J
\nonumber\\
L_F &=& -\frac{i}{2}\;\det(e)\;e^\mu_I\;\{
[\sum_\alpha\; \psi_\alpha^\dagger\; \tilde{\sigma}^I 
\nabla^{(L)}_\mu\; \psi_\alpha - c.c.]
-\sum_\beta\; \chi_\beta^\dagger\; \underset{\sim}{\sigma}^I 
\nabla^{(R)}_\mu\; \chi_\beta - c.c.]
\}
-\det(e)\;V
\ea
Here $\alpha,\beta$ label left chiral and right chiral fermion species 
respectively and $V$ is a real valued potential given by linear combinations 
of Dirac type and Majorana type bilinear mass terms 
of the form 
\be \label{3.2}
D_{\beta\alpha}=\chi_\beta^\dagger \psi_\alpha,\; 
M_{\alpha\alpha'}=[\psi^c_\alpha]^\dagger \psi_{\alpha'},\;  
M_{\beta\beta'}=[\chi^c_\beta]^\dagger \chi_{\beta'},\;  
\ee
and their complex conjugates.
Such a potential is general enough to accommodate the mass terms currently 
present in the (right chiral neutrino extended) standard model including the 
Cabbibo-Kobayashi-Maskawa (CKM) quark flavour and  
Pontecorvo-Maki-Nakagawa-Sakata (PMNS) neutrino flavour mixing matrices as well 
as Majorana mass terms. 
The potential arises from the Yukawa and Majorana couplings to the Higgs field $\Phi$ 
(complex iso dublett) and depends (anti-)linearly on it by forming the usual 
left chiral 
iso dubletts $l$ (out of u and d type quarks and of 
electron and neutrino type lepton
respectively per generation) and then the isospin invariants  $\Phi^\dagger l, \Phi^T \epsilon l$ etc. 

These details will be immaterial for what follows. In particular, we can 
streamline the      
discussion by observing that (recall (\ref{2.36})
\be \label{3.3}
-([\chi_\beta]^\dagger \underset{\sim}{\sigma}^I\nabla^{(R)} \chi_\beta)^\ast
=
([\chi_\beta^c]^\dagger \tilde{\sigma}^I\nabla^{(L)} \chi^c_\beta
\ee
so that we can discuss everything in terms of left chiral spinors if 
we include into the $\alpha$ labels the $\beta$ labels with 
$\psi_\beta=\chi_\beta^c$. Furthermore the whole analysis is linear in 
the sum over $\alpha$ which can therefore can also be dropped for what 
follows. Similarly, a Dirac or Majorana mass terms can be equivalently written in terms 
of $\psi,\psi^\ast, (\chi^c), (\chi^c)^\ast$ so that only left chiral spinors are needed.

To perform the canonical analysis which will deal with Poisson brackets,
we must specify how one treats the ``classical'' fermion fields $\psi$. 
A possible viewpoint is that they are Grassmann valued so that also 
classically they anti-commute \cite{14} which then makes canonical 
quantisation of the corresponding anti-Poisson brackets 
in terms of anti-commutators an isomorphism of (graded) Lie algebras. 
Here we avoid this discussion by observing that in the canonical analysis 
we only require Poisson brackets between bosonic expressions bilinear 
in the fermions displayed in (\ref{3.2}) and (\ref{3.3}) which we 
``dequantise'' by writing it as $\{.,.\}:=-i[.,.]$, perform 
unambiguous algebraic operations in terms of commutators and anti-commutators 
and use the only possible equal time canonical anti-commutation relations 
\be \label{3.4}
[\psi_A(x),\psi_B(y)]_+=[\psi_A^\ast(x),\psi_B^\ast(y)]_+=0,\;
[\psi_A(x),\psi_B^\ast(y)]_+=\delta_{AB}\delta(x,y)
\ee
with $A,B,C,..=1,2$
which is enforced by both Fermi statistics and positivity of the 
anti-commutator (as a bi-distribution). This in particular means that 
the $^\ast$ operation reverses order, e.g. 
\be \label{3.5}
[\psi_A^\ast(x)\psi_B(y)]^\ast=
\psi_B^\ast(y)\psi_A(x)
\ee
This procedure will ensure a proper quantisation of the fermionic contribution
to the Hamiltonian.

\subsection{The 3+1 split}
\label{s3.2}

By global hyperbolicity we may foliate $M$ into spacelike hypersurfaces 
$\Sigma_t=Y_t(\sigma)$ labelled by a time parameter $t$. These leaves of 
the foliation are diffeomorphic to a fixed 3-manifold $\sigma$ via 
a 1-parameter family of embeddings $Y_t$ which we may think of as
providing a 4-diffeomorphism $Y:\mathbb{R}\times \sigma \to M;\;
(t,x)\mapsto X=Y(t,x)=Y_t(x)$. Here we denote by $x^a,\;a=1,2,3$ 
coordinates on $\sigma$ and can decompose the timelike vector field 
$T^\mu=\partial_t Y^\mu$ into the timelike unit normal $n^\mu$ to those 
leaves and the tangential vector fields $Y^\mu_a:=\partial_a Y^\mu$
defining lapse function $N$ and shift vector field $N^a$
\be \label{3.6}
T=N\; n+N^a Y_a
\ee
The spacetime metric is conveniently expressed in those adapted so called 
Arnowitt-Deser-Misner (ADM) coordinates 
\be \label{3.7}
g_{tt}=g_{\mu\nu} T^\mu T^\nu=-N^2+q_{ab} N^a N^b,\;
g_{ta}=g_{\mu\nu} T^\mu Y^\nu_a=q_{ab} N^b,\;
g_{ab}=g_{\mu\nu} Y^\mu_a Y^\nu_b=:q_{ab}
\ee
The three metric $q$ of Euclidian signature is intrinsic to the spacelike 
leaves of the foliation. The inverse components are readily computed to 
be given by 
\be \label{3.7a}
g^{tt}=-\frac{1}{N^2},\;
g^{ta}=-\frac{N^a}{N^2},\;
g^{ab}=q^{ab}-\frac{N^a N^b}{N^2}
\ee
where $q^{ac} q_{cb}=\delta^a_b$ is the inverse of $q_{ab}$ in the 3d sense.
In particular the unit timelike normal and co-normal has components 
\be \label{3.8}
n^t=\frac{1}{N},\;n^a=-\frac{N^a}{N},\;
n_t=-N,\; n_a=0
\ee

These facts are standard knowledge in GR. We display them here to construct 
a co-tetrad parametrised by twelve functions $e_a^I$ and the four functions 
$N,N^a$ without specifying a particular Lorentz symmetry gauge. 
We thus need to write $e_t^I$ in terms of these.
Note that 
the functions $g_{\mu\nu}$ and thus 
\be \label{3.9}
N^a=q^{ab} g_{tb},\; N^2=-g_{tt}+q^{ab}\; g_{ta}\; g_{tb},\; q_{ab}=g_{ab}
\ee 
are manifestly Lorentz invariant. To arrive at the desired parametrisation 
it is convenient to introduce the Lorentz co-vector
\be \label{3.10}
m_I:=\frac{1}{3!}\; \frac{1}{\sqrt{\det(q)}}
\;\epsilon^{abc}\;\epsilon_{IJKL}\; 
e_a^J\; e_b^K\; e_c^L
\ee
with 
$\epsilon^{abc}:=\epsilon^{tabc}, \epsilon_{0123}=1$. Note that $m_I e_a^I=0, m_I m^I=-1$ is 
unit timelike and future oriented $m_0>0$ when $\det(e_\mu^I)>0$, entirely constructed from $e_a^I$ because $q_{ab}=e_a^I 
e_{bI}$ and linearly independent of the $e_a^I$ which is why we can 
expand
\be \label{3.11}
e_t^I=N^a e_a^I-N \; m^I
\ee 
That the expansion coefficients take the form displayed in (\ref{3.11}) can 
be verified by contracting with $e_{aI}$ and $m_I$ respectively exploiting 
that
\be \label{3.12}
\frac{1}{3!} \epsilon^{abc} \epsilon_{IJKL} e_t^I \;
e_a^J\; e_b^K\; e_c^L
=\frac{1}{4!} \epsilon^{\mu\nu\rho\sigma} \epsilon_{IJKL} e_\mu^I \;
e_\nu^J\; e_\rho^K\; e_\sigma^L=\det(e)=\sqrt{-\det(g)}=N\sqrt{\det(q)}
\ee
Formula (\ref{3.11}) therefore provides the desired parametrisation.

We will also need similar parametrisations for the tetrad 
$e^\mu_I=g^{\mu\nu}\eta_{IJ} e_\nu^J$ itself. We find 
\be \label{3.13}
e^t_I=g^{tt} e_{tI}+g^{ta} e_{aI}=\frac{1}{N} m_I,\;
e^a_I=g^{at} e_{tI}+g^{ab} e_{bI}=q^{ab}\; e_b^I-\frac{N^a}{N} m_I
=:\hat{e}^a_I-N^a e^t_I
\ee
Note the difference between $e^a_I$ and $\hat{e}^a_I$: The latter expression 
just depends on the $e_b^J$ while the former also depends on $N,N^a$.

Next we use the well known Gauss-Codazzi relation 
\be \label{3.14}
R[g]=[K_{ac} K_{bd}-K_{ab} K_{cd}]\;q^{ab}\; q^{cd}+R[q]
\ee
which expresses the Ricci scalar of the 4-metric $g$ in terms of the 
Ricci scalar of the 3-metric $q$ and the extrinsic curvature of the 
hypersurfaces 
\be \label{3.15}
K_{\mu\nu}=q_\mu^\rho\; q_\nu^\sigma \; \nabla_\rho \; n_\sigma,\;
q_\mu^\nu=g_\mu^\nu+n_\mu n^\nu
\ee
for which one finds the ADM components 
\be \label{3.16}
K_{ab}=Y^\mu_a Y^\nu_b=\frac{1}{2N}[\partial_t q_{ab}-
({\cal L}_{\vec{N}} q)_{ab}],\;\;
{\cal L}_{\vec{N}} q]_{ab}=N^c q_{ab,c}+2N^c_{,(a} q_{b)c}
\ee
in terms of the time and Lie derivatives with respect to $N^a$ respectively 
of the 3 metric.

\subsection{Conjugate momenta and symplectic structure}
\label{s3.3}

The dependence of $R[g]$ on $\dot{q}_{ab}$ will be 
particularly important as it determines the Legendre transformation to 
the Hamiltonian formulation. It is well known and immediate to see that 
(\ref{3.14}) does not involve $\dot{N},\dot{N}^a$. Thus $L_G$ does not 
depend on $\dot{e}_t^I$.

In fact, it is clear from the outset that neither $L_G$ nor $L_F$ depend on 
$\dot{e}_t^I$ because the only derivatives of the tetrad that enter both 
expressions is through the spin connection $\Gamma_\mu\;^{IJ}$ which 
however involves only exterior derivatives $\partial_{[\nu} e_{\rho]}^J$,
see (\ref{2.15}), (\ref{2.17}) and (\ref{2.18}). Thus, we obtain the 
{\it primary constraint} that the momentum $P^t_I$ conjugate to $e_t^I$ 
vanishes. This in complete analogy to Maxwell theory whose Lagrangian 
depends only on the exterior derivatives $\partial_{[\mu} A_{\nu]}$ of the 
vector potential $A_\mu$ so that the momentum $P^t$ conjugate to $A_t$ 
vanishes. 

Before we extract the dependence of $L_F$ on $\dot{e}_a^I$ we note its 
dependence on the fermionic time derivatives which is given by 
\be \label{3.17}
\Theta_F:=
-\frac{i}{2}\; e^t_I\; [\psi^\dagger\; \tilde{\sigma}^I\; \dot{\psi}-c.c.]\;
\det(e)
\ee
The problem is that if we define the coefficient of $\dot{\psi}_A$ in this 
expression as the momentum $\pi^A$ conjugate to $\psi_A$ then the Poisson 
brackets between $\pi^A$ and the the gravitational momenta $P^\mu_I$ 
conjugate to $e_\mu^I$ will not vanish. Thus we would not have ``normal
statistics'' between bosonic and fermionic fields. Moreover, that Poisson 
bracket would depend non-linearly on bosonic and fermionic fields which 
would make it difficult if not impossible to find Hilbert space 
representations of the corresponding canonical (anti-) commutation relations
(CCR, CAR) and adjointness relations. We therefore at this point depart from 
\cite{1} and rewrite (\ref{3.17}) in terms of more suitable fields. 
To this end we note the identity (see (\ref{3.12}), (\ref{3.13})
\be \label{3.18}
\Theta_F:=
-\frac{i}{2}\; m_I\; [\tilde{\psi}^\dagger\; \tilde{\sigma}^I\; 
\dot{\tilde{\psi}}-c.c.],\;\;\tilde{\psi}:=[\det(q)]^{1/4}\; \psi
\ee
Note that $\tilde{\psi}$ is a {\it half-density} whose usefulness and 
naturalness was 
observed several times \cite{1,3,4}. Note also that in the time gauge 
$e^t_j=0$ we have $m_I=\delta^0_I$ and then (\ref{3.18}) would already 
be independent of $e_\mu^I$ when written in terms of $\tilde{\psi}$.

As we do not wand to fix any gauge prior to the constraint analysis, we have 
to keep $m_I$ a general future oriented ($m_0>0$) unit timelike vector.
This means that the matrix
\be \label{3.19}
h^2:=m_I \tilde{\sigma}^I
\ee
is positive definite and thus has a square root. The unique square root 
which is everywhere regular in particular at  $m_I=\delta^0_I$ is given 
by
\be \label{3.20}
h=\frac{1}{\sqrt{2(m_0+1)}}[(m_0+1)\;1_2+\delta^{jk}\;m_j\sigma_k]
=\frac{1}{\sqrt{2(m_0+1)}}[h^2+1_2]
\ee
as one can quickly check using $m_0^2=1+\vec{m}^2$. 
The explicit inverse of (\ref{3.20}) is given by 
\be \label{3.21}
h^{-1}=\frac{1}{\sqrt{2(m_0+1)}}[(m_0+1)\;1_2-\delta^{jk}\;m_j\sigma_k]
=\frac{1}{\sqrt{2(m_0+1)}}[h^{-2}+1_2]
\ee
This suggests to introduce 
\be \label{3.22}
\hat{\psi}:=h\;\tilde{\psi}=h\;[\det(q)]^{1/4} \; \psi
\ee
and to write 
\be \label{3.23}
-\Theta_F
=\frac{i}{2}[(h^{-1}\hat{\psi})^\dagger\; h^2\; (h^{-1} \hat{\psi})_{,t}-c.c.]
=\frac{i}{2}[\hat{\psi}^\dagger\; \dot{\hat{\psi}}-c.c.]
+\frac{i}{2}\;\hat{\psi}^\dagger\;[h\;(h^{-1})_{,t}-(h^{-1})_{,t}\; h] 
\hat{\psi}
\ee
where Hermiticity of $h,h^{-1}$ was used. The second term in (\ref{3.23}) 
contributes only to the momentum conjugate to $e_a^I$ because it just 
depends 
on $m_I$, in particular, there is still no dependence on 
$\dot{e}_t^I$, while the first term takes the standard form that one has 
for the kinetic term of fermions in flat space.

We have explicitly
\ba \label{3.24}
&& h\;(h^{-1})_{,t}-(h^{-1})_{,t}\; h
= h^{-1} \; \dot{h}-\dot{h} h^{-1}
=\frac{1}{2(m_0+1)}
[(m_0+1)\;1_2-m^j \sigma_j,\dot{m}_0\; 1_2+\dot{m}^k \sigma_k] 
\nonumber\\
&=&-\frac{i}{m_0+1}\epsilon_{jkl}\; m^j\; \dot{m}^k\; \sigma_l
=-N\frac{i}{m_0+1}\epsilon_{jkl}\; m^j\; \dot{e}^t_k\; \sigma_l
\nonumber\\
&=& N\frac{i}{m_0+1}\epsilon_{jkl}\; m^j\; 
e^t_I \dot{e}_\mu^I\;e^\mu_k \sigma_l
\nonumber\\
&=& N\frac{i}{m_0+1}\epsilon_{jkl}\; m^j\; 
e^t_I \dot{e}_a^I\;e^a_k \sigma_l
\nonumber\\
&=& \frac{i}{m_0+1}\epsilon_{jkl}\; m^j\; 
m_I \dot{e}_a^I\;e^a_k \sigma_l
\ea
where we exploited $\epsilon_{jkl} m_j m_k=0$ and $N e^t_I=m_I$ 
several times. Thus 
\be \label{3.25}
\Theta_F=-\frac{i}{2}[\hat{\psi}^\dagger\;\dot{\hat{\psi}}-c.c]
+
[\frac{1}{2(m_0+1)}\epsilon_{jkl}\; m^j\; e^a_k\; \hat{F}_l \; 
m_I]\; \dot{e}_a^I 
=:\hat{\Theta}_F+[\hat{P}_F]^a_I\;\dot{e}_a^I
\ee
where we have introduced the real valued quantity               
\be \label{3.26}
\hat{F}_l:=\hat{\psi}^\dagger \sigma_l \hat{\psi}
\ee
which will appear in many expressions that follow and we have set 
\be \label{3.26a}
[\hat{P}_F]^\mu_I=\frac{1}{2(m_0+1)}\epsilon_{jkl}\; m^j\; e^\mu_k\; 
\hat{F}_l \; m_I
\ee
which implies $[\hat{P}_F]^t_I=0$.

It remains to rewrite $L_F-\Theta_F$ in terms of 
$\hat{\psi},\hat{\psi}^\dagger$ and to extract its dependence on 
$\dot{e}_a^I$. Since $L_F-\Theta_F$ only depends on spatial fermionic 
derivatives, the only time derivatives that remain indeed resign in the 
spin connection. The spin connection contribution to $L_F-\Theta_F$ is 
given by 
\be \label{3.27}
-\det(e) \;\{\frac{i}{2}\;[\psi^\dagger \tilde{\sigma}^I \tau_l\;\psi\;
(-\frac{1}{2}\epsilon^{0l}\;_{JK}+\delta^0_{[J} \delta^l_{K]})-c.c.]\}
\; \Gamma_I\;^{JK} =: J^{IJK}\; \Gamma_{IJK}
\ee
where 
\be \label{3.28}
\Gamma_{IJK}:=e^\mu_I\; \Gamma_{\mu JK}
=e^\mu_I e^\nu_J \;\partial_{[\mu} e_{\nu] K}
-e^\mu_I e^\nu_K \;\partial_{[\mu} e_{\nu] J}
-e^\mu_J e^\nu_K \;\partial_{[\mu} e_{\nu]_I}
=e^{[\mu}_I e^{\nu]}_J \;\partial_\mu e_{\nu K}
-e^{[\mu}_I e^{\nu]}_K \;\partial_\mu e_{\nu J}
-e^{[\mu}_J e^{\nu]}_K \;\partial_\mu e_{\nu I}
\ee
It follows that 
\be \label{3.29}
J^{IJK} \Gamma_{IJK}=\hat{J}^{IJK} e^{[\mu}_I e^{\nu]}_J \partial_\mu 
e_{\nu K},\;
\hat{J}^{IJK}=J^{IJK}-J^{JIK}-J^{KIJ}
\ee
Note that $J^{IJK}=-J^{IKJ}$ while $\hat{J}^{IJK}=-\hat{J}^{JIK}$ have 
different symmetries.
Hence the time derivative contribution to $L_F-\Theta_F$ is given by 
\be \label{3.29a}
\hat{J}^{ta}\;_I\; \dot{e}_a^I,\;\;
\hat{J}^{\mu\nu K}=\hat{J}^{IJK}\; e^\mu_I e^\nu_J 
\ee
Note that $\hat{J}^{\mu\nu}\;_I=-\hat{J}^{\nu\mu}\;_I$, in particular 
$\hat{J}^{tt}\;_I=0$. Summarising we find 
\be \label{3.30}
L_F=\hat{\Theta}_F+[P_F]^a_I\;\dot{e}_a^I+L^S_F,\;\;
\hat{\Theta}_F=-\frac{i}{2}(\hat{\psi}^\dagger\dot{\hat{\psi}}-c.c.),\;\;
[P_F]^a_I=[\hat{P}_F]^a_I+\hat{J}^{ta}\;_I
\ee
where the ``spatial part'' $L^S_F$ does not contain time derivatives of 
any field. 

Thus the momentum conjugate to $e_a^I$ is given by 
\be \label{3.31}
P^a_I=\frac{\partial(L_G+L_F)}{\partial \dot{e}_a^I}
=[P_G]^a_I+[P_F]^a_I,\;\;
[P_G]^a_I=2\;N\sqrt{\det(q)}\; [K^{bc}-K q^{bc}]\;
\frac{1}{2N}\;\frac{\partial \dot{q}_{bc}}{\partial \dot{e}_a^I} 
=2\; P^{ab}\; e_{bI} 
\ee
with 
\be \label{3.32}
P^{ab}=\sqrt{\det(q)}[q^{ac} q^{bd}-q^{ab}\; q^{cd}]\; K_{cd}
\ee
and it was used that $K_{[ab]}=0$ by construction.

The momentum conjugate to $\hat{\psi}_A$ is given by 
$\hat{\pi}^A=-i\hat{\psi}^\ast_A$. To justify this, taking 
spinors as classically commuting, one should decompose 
$\hat{\psi}_A=\rho_A + i \iota_A$ with $\rho_A^\ast=\rho_A,\; 
\iota_A^\ast=\iota_A$. Then 
$\hat{\Theta}_F=\rho^A\dot{\iota}_A-\iota^A\dot{\rho}_A$
hence the momentum $\sigma^A,\kappa^A$ 
conjugate to 
$\rho_A,\iota_A$ is respectively given by $-\iota^A,\rho^A$,
i.e. transporting indices with $\delta_{AB},\delta^{AB}$
we have 
$\{\kappa_A(x),\iota_A(y)\}=\{\sigma_A(x),\rho_B(y)\}=\delta_{AB}\delta(x,y)$, all 
others vanishing. Thus we are 
confronted with second class constraints $C_A=\kappa_A-\rho_A=0,\;C'_A
=\sigma_A+\iota_A=$ which obey $\{C_A(x),C'_B(y)\}=2 \delta_{AB}\delta(x,y)$, 
all others vanishing. The Dirac bracket
\be \label{3.33}
\{F,G\}^\ast=\{F,G\}
+\frac{\delta}{2}\{F,C_A\} \delta^{AB} \{C'_B,G\}   
-\frac{\delta}{2}\{G,C_A\} \delta^{AB} \{C'_B,G\}   
\ee 
then obeys $\{F,C_A\}^\ast=\{F,C'_A\}^\ast=0$ and gives $\{\rho_A(x),\iota_B(y)\}^\ast=\delta\;\delta_{AB}/2$ all others 
vanishing. Thus
$\{-i\hat{\psi}_A(x)^\ast,\hat{\psi}_B(y)\}^\ast=\delta_{AB}\delta(x,y)$ 
or equivalently
$\{\hat{\psi}_A(x),i\hat{\psi}_B(y)^\ast\}^\ast=\delta_{AB}\delta(x,y)$. One now observes that 
for algebra elements $A,B,C$ we have 
\be \label{3.33a}
[AB,C]=A[B,C]+[A,C]B=A[B,C]-[C,A]B=A [B,C]_+ -[A,C]_+ B=A[B,C]_+ -[A,C]_+ B
\ee
Since the Lagrangian and therefore the Hamiltonian is bi linear in the fermion fields, this means 
that as long as the rule for computing $[\psi_A,\psi_B^\ast]$ and $[\psi_A,\psi_B^\ast]_+$ agrees we 
can quantise the Poisson bracket either as commutator or as anti commutator without changing 
the Heisenberg equations of motion for a single fermion field. Accordingly, in agreement with the spin statistics theorem
we quantise the above Dirac bracket for fermion fields as $\{.,.\}^\ast= \to i^{-1}[.,.]_+$ whence
$[\hat{\psi}_A(x),i\hat{\psi}_B(y)^\ast=i\delta_{AB}\delta(x,y)$. In classical considerations we define 
the Poison brackets $\{.,.\}$ by replacing it by $[.,]/i$, use the algebraic relations 
for $[.,.], [.,.]_+$ (in particular paying attention to order) and finally when the entries have been reduced to 
commutators between elementary bosonic fields and anti-commutators between elementary fermionic 
fields we replace we replace $[.,.], [.,.]_+$ by $-i \{.,.\}, -i\{.,.\}_+$ respectively (dequantisation rule).
Formally, this is equivalent to the anti bracket formalism.\cite{1}. This reasoning is in
agreement with the standard CAR quantisation rule of QFT in flat spacetime.

\subsection{Legendre transform and primary constraints}
\label{s3.4}

We can now perform the Legendre transform. From 
(\ref{3.31}) and (\ref{3.32})
we conclude 
\be \label{3.34}
2\; P^{ab} \; e_{bI}=P^a_I-(P_F)^a_I
\ee
which due to $P^t_I=[P_F]^t_I=0$ implies the six additional primary constraints 
\be \label{3.35}
G^{\mu\nu}:=e^{[\mu}_I (P^{\nu]I}-[P_F]^{\nu]I})=0
\ee
or equivalently by contracting with the co-tetrad
\be \label{3.36}
G_{IJ}=2 e_{\mu I} e_{\nu J} G^{\mu\nu}=
2 e_{\mu [I} \;(P^\mu_{J]} -[P_F]^\mu_{J]})=0
\ee

Thus, together with $P^t_I=0$ we have now ten primary constraints which show
up in the Legendre transform because we cannot solve the momenta for the 
velocities $u^I=\dot{e}_t^I+e^{bI} e_{tJ} \dot{e}_b^J,\; v_a:=\dot{e}_a^I e_{tI},\; w_{ab}:=\dot{e}_{[a}^I e_{b]I}$, only for 
$\dot{q}_{ab}=2\dot{e}_{(a}^I e_{b)I}$ which is encoded in $P^{ab}$ through
$K_{ab}$:
\be \label{3.37}
\dot{q}_{ab}=
2N K_{ab}+[{\cal L}_{\vec{N}} q]_{ab}
=2N\frac{q_{ac} q_{bd}-\frac{1}{2}q_{ab} q_{cd}}{\sqrt{\det(q)}}\;P^{cd}
+[{\cal L}_{\vec{N}} q]_{ab}
\ee
and where from (\ref{3.32}) $P^{ab}$ is an abbreviation for
\be \label{3.38a}
P^{ab}:=\frac{1}{2}\;
[P^{(a}_I-(P_F)^{(a}_I]\;e^{b)I}
\ee

The Legendre transformation gives the Hamiltonian density
\be \label{3.39}
H
=\hat{\Theta}_F+P^\mu_I \dot{e}_\mu^I-L
=P^t_I \dot{e}_t^I+(P^a_I-[P_F]^a_I) \dot{e}_a^I-L_G-L_F^S
\ee
and we have with $P_G:=P-P_F$ 
\ba \label{3.38}
&& 
P^t_I \dot{e}_t^I+[P_G]^a_J e^{\mu J} e_{\mu I} \dot{e}_a^I
=P^t_I [\dot{e}_t^I+e^{bI} e_{tJ} \dot{e}_b^J]
\nonumber\\
&& +2\;[P_G]^{[a}_J e^{t] J} [e_{t I} \dot{e}_a^I]
+[P_G]^{[a}_J e^{b] J} [e_{[b I} \dot{e}_{a]}^I]
+[P_G]^{(a}_J e^{b) J} [e_{(b I} \dot{e}_{a)}^I]
\nonumber\\
&=& P^t_I\; u^I+G^{ta}\;v_a+G^{ab} \epsilon_{abc} w^c+P^{ab}\dot{q}_{ab}
\ea
which displays the ten primary constraints and the interpretation of their 
respective Lagrange multipliers $u^I,v_a,w^a$ in terms of velocities.

The Hamiltonian therefore just depends on the combination $P^{ab}$ 
displayed in (\ref{3.38}) because $\dot{q}_{ab}$ can be expressed 
entirely in terms of $P^{ab}$ via (\ref{3.37}). Since $L_G$ depends 
quadratically on $K_{ab}$ and thus $P^{ab}$ and $P^{ab}$ depends quadratically
on the fermions via $P_F$ it would seem that the Hamiltonian contains a 
4-fermion interaction term. However, this is not the case! We have 
the identity
\be \label{3.40}
P^{ab}:=\frac{1}{2} [P-P_F]^{(a}_I e^{b)I}
=\frac{1}{2}\; P^{(a}_I\; \hat{e}^{b)I}-G^{t(a} N^{b)},\;
\hat{e}^a_I:=q^{ab} \; e_b^I
\ee
i.e. modulo a primary constraint,
(\ref{3.40}) does not depend on the fermionic degrees at all and 
it also does not depend on $e_t^I$ or $N, N^a$ because $\hat{e}^a_I$ in 
contrast to $e^a_I$ does not depend on $e_t^I$, see (\ref{3.13}). To 
prove this remarkable identity we use (\ref{3.13}) to write
\be \label{3.41}
[P_G]^{(a}_I\; e^{b)I}=
[P_G]^{(a}_I\; \hat{e}^{b)I}-
[P_G]^{(a}_I\; N^{b)}\; e^{tI}=
[P_G]^{(a}_I\; \hat{e}^{b)I}-
G^{t(a}\; N^{b)}=
P^{(a}_I\; \hat{e}^{b)I}-[P_F]^{(a}_I\; \hat{e}^{b)I}-
G{t(a}\; N^{b)}
\ee
We begin with the piece $\hat{P}_F$ 
of $P_F=\hat{P}_F+J$ in $P=P_G+P_F$, see (\ref{3.26a}), 
(\ref{3.29a}) and (\ref{3.30})
\be \label{3.42}
[\hat{P}_F]^{(a}_I\; \hat{e}^{b)I}
=\frac{1}{2(m_0+1)}\epsilon_{jkl}\; m^j\; e^{(a}_k\; 
F_l \; m_I]\; \hat{e}^{b)I}
=0
\ee
since $m_I e_a^I=0$ by construction.
Next
\ba \label{3.43}
J^{t(a}\;_K\; \hat{e}^{b)K}
&=& e^t_I\; e^{(a}_J\; \hat{J}^{IJK}\; e^{b)}_K
= e^t_I\; [\hat{e}^{(a}_J-N^{(a} e^t_J]\; \hat{J}^{IJK}\; e^{b)}_K 
\nonumber\\
&=&
e^t_I\; \hat{e}^{(a}_J\; \hat{J}^{IJK}\; e^{b)}_K
=
e^t_I\; \hat{e}^{(a}_J\; 
[J^{IJK}-J^{JIK}-J^{KIJ}]\; \hat{e}^{b)}_K 
\nonumber\\
&=&
-2\; e^t_I\; \hat{e}^{(a}_J\; \hat{e}^{b)}_K \; J^{KIJ} 
=-2\; e^t_I\; q^{c(a}\; q^{b)d} e_{cJ}\; e_{dK} \; J^{KIJ} 
\nonumber\\
&=&
i\; e^t_I\; q^{c(a}\; q^{b)d} e_{cJ}\; e_{dK} \; \det(e)\;
[\psi^\dagger\tilde{\sigma}^K\tau_l\psi\;(-\epsilon^{0lIJ}/2+
i\eta^{0[I}\eta^l_{J]l})-c.c.]
\nonumber\\
&=&
i\; e^t_I\; q^{c(a}\; q^{b)d} e_{cJ}\; e_{dK} \; \det(e)\;
\psi^\dagger\;\{
-\frac{1}{2}\epsilon^{0lIJ}\;
(\tilde{\sigma}^K\tau_l+\tau_l\tilde{\sigma}^K)
+i\eta^{0[I}\eta^l_{J]l}\;
[\tilde{\sigma}^K,\tau_l]\}\psi
\nonumber\\
&=&
i\; e^t_I\; q^{c(a}\; q^{b)d} e_{cJ}\; e_{dK} \; \det(e)\;
\psi^\dagger\;\{
\frac{i}{4}\epsilon^{0lIJ}\;
(\tilde{\sigma}^K\sigma_l+\sigma_l\tilde{\sigma}^K)
+\frac{1}{2}\eta^{0[I}\eta^{J]l}\;
[\tilde{\sigma}^K,\sigma_l]\}\psi
\nonumber\\
&=&
i\; e^t_I\; q^{c(a}\; q^{b)d} e_{cJ}\; \det(e)\;
\psi^\dagger\;\{
\frac{i}{2}\epsilon^{0lIJ}\;
(e_{d0}\sigma_l+e_{dl} 1_2)
+i\eta^{0[I}\eta^l_{J]l}\;\epsilon_{klm}\; e_{dk}\; \sigma_m
\}\psi
\nonumber\\
&=&-\frac{1}{2}\;q^{c(a}\; q^{b)d}\; \det(e)\;
\psi^\dagger\;\{
\epsilon^{0lij}\; e^t_i\; e_{cj}\;
(e_{d0}\sigma_l+e_{dl} 1_2)
+(e^{t0} e_c^l-e^{tl} e_c^0)\;\epsilon_{klm}\; e_{dk}\; \sigma_m
\}\psi
\nonumber\\
&=&-\frac{1}{2}\;q^{c(a}\; q^{b)d}\; \det(e)\;
\;\{
\epsilon^{lij}\; e^t_i\; e_{cj}\; e_{d0}\;F_l
-\epsilon_{klm}\; e^{tl} e_c^0 \;e_{dk}\; F_m\}
\nonumber\\
&=&-\frac{1}{2}\;q^{c(a}\; q^{b)d}\; \det(e)\; e_{d0}\; F_l\;
\;\{
\epsilon^{lij}\; e^t_i\; e_{cj}\;
+\epsilon_{jil}\; e^{ti} e_{cj}\}
=0
\ea
where in the first step (\ref{3.13}) and 
antisymmetry of $\hat{J}^{IJK}$ in $I,J$ was used,
in the second we expanded $\hat{J}$ in terms of $J$ and used antisymmetry 
of $J^{IJK}$ in $J,K$, in the third we expanded the tetrad in terms of the 
co-tetrad, in the fourth we used the definition of $J$, in the fifth we 
carried out $c.c.$ using $(\tilde{\sigma}^K)^\dagger=\tilde{\sigma}^K,\;
\tau_l^\dagger=-\tau_l$, in the sixth we used $\tau_l=-i\sigma_l/2$,
in the seventh the algebra of Pauli matrices, in the eighth we carried out the 
sum over $I,J$, in the ninth we used the symmetry in $c,d$ and abbreviated
$F_l=\psi^\dagger \sigma_l\psi$, in the tenth we relabelled 
$m\to l, l\to i, k\to j$ as well as $c\leftrightarrow d$ in 
the second term and used $e_c^0=-e_{c0}$. 
 
In summary, the Hamiltonian is given by 
\ba \label{3.44}
H &=& P^t_I\; u^I+ v^{IJ}\; G_{IJ}
+P^{ab}\;[2N K_{ab}+({\cal L}_{\vec{N}}\;q)_{ab}]
-N\sqrt{\det(q)}\;[K^{ab}\; K_{ab}-K^2]+R[q]]-L_F^S
\nonumber\\
&=& 
P^t_I\; u^I+ v^{IJ}\; G_{IJ}+P^{ab}\;({\cal L}_{\vec{N}}\;q)_{ab}+
N\;[\frac{1}{\sqrt{\det(q)}}\;[P^{ab}\; P_{ab}-\frac{1}{2}\;P^2]-R[q]\;
\sqrt{\det(q)}]
-L_F^S
\ea
where we used (\ref{3.37}), redefined $u^I,v_a, w^a$ in order to collect
various terms proportional to the $G_{IJ}$ and where from now on $P^{ab}$ 
is just an abbreviation for  
\be \label{3.45}  
P^{ab}:=\frac{1}{2} P^{(a}_I q^{b)c}\; e_c^I=\frac{1}{2} \;P^{(a}_I 
\hat{e}^{b)I}
\ee

We now turn to the explicit expression for 
\be \label{3.46}
L_F^S=-\frac{i}{2}\;\det(e)\;\{
e^\mu_I\;\psi^\dagger\tilde{\sigma}^I \Gamma_\mu^{(L)\prime}\psi
+e^a_I\;\psi^\dagger\tilde{\sigma}^I\;\partial_a\psi-c.c.\}=:L_F^S(1)+L_F^S(2)
\ee
where the prime accounts for the fact that terms proportional to 
$\partial_t e_a^I$ have been removed. We write, using (\ref{3.13}) 
\ba \label{3.47}
L_F^S(2) &=& -\frac{i}{2}\;\det(e)\;
e^a_I\{\psi^\dagger\tilde{\sigma}^I\;\partial_a\psi-c.c.\}
\\
&=& -\frac{i}{2}\;\det(e)\;
\hat{e}^a_I\{\psi^\dagger\tilde{\sigma}^I\;\partial_a\psi-c.c.\}
-\frac{i}{2}\;N^a\;\det(e)\; 
\{e^t_I\psi^\dagger\tilde{\sigma}^I\;\partial_a\psi-c.c.\}=:L_F^S(21)+L_F^S(22)
\nonumber
\ea
and note that the second term will contribute to the spatial diffeomorphism
constraint. Next we have
\be \label{3.48}  
L_F^S(1)=-\frac{i}{2}\;\det(e)\;\{
e^\mu_I\;\psi^\dagger\tilde{\sigma}^I \Gamma_\mu^{(L)\prime}\psi -c .c.\}
=
-\frac{i}{2}\;\det(e)\;\{\psi^\dagger\tilde{\sigma}^I\tau_l\psi
(-\epsilon^{0lJK}/2+i\eta^{0[J} \eta^{K]l})-c.c\}
 \Gamma'_{IJK}
\ee
where 
\ba \label{3.49}
\Gamma'_{IJK}
&=&
e^a_{[I} e^b_{J]} (\partial_a e_{bK})
-e^t_{[I} e^a_{J]} (\partial_a e_{tK})
-(J\leftrightarrow K)+(K\leftrightarrow I)
\nonumber\\
&=&
(\hat{e}^a_{[I} \hat{e}^b_{J]}+2 N^a \hat{e}^b_{[I} e^t_{J]})\;
(\partial_{[a} e_{b]K})
-e^t_{[I} \hat{e}^a_{J]} (\partial_a [N^b e_{bK}-N^2\;e^t_K])
-(J\leftrightarrow K)+(K\leftrightarrow I)
\nonumber\\
&=&
(\hat{e}^a_{[I} \hat{e}^b_{J]}+2 \frac{N^a}{N} \hat{e}^b_{[I} m_{J]})\;
(\partial_{[a} e_{b]K})
-m_{[I} \hat{e}^a_{J]}\frac{1}{N} (\partial_a [N^b e_{bK}-N\;m_K])
-(J\leftrightarrow K)+(K\leftrightarrow I)
\nonumber\\
&=& \hat{e}^a_{[I} \hat{e}^b_{J]} \;(\partial_a e_{bK})
+\frac{1}{N}\{
+2\;N^a \hat{e}^b_{[I} m_{J]})\;(\partial_{[a} e_{b]K})
+\hat{e}^a_{[I}\; m_{J]}\;  (\partial_a [N^b e_{bK}-N\;m_K])]\}
-(J\leftrightarrow K)+(K\leftrightarrow I)
\nonumber\\
&=& \hat{e}^a_{[I} \hat{e}^b_{J]} \;(\partial_a e_{bK})
+\frac{1}{N}\; \hat{e}^a_{[I}\; m_{J]}\;
\{N^b \;(\partial_b e_{aK})-\partial_a e_{bK})
+(\partial_a [N^b e_{bK}-N\;m_K])]\}
-(J\leftrightarrow K)+(K\leftrightarrow I)
\nonumber\\
&=& \hat{e}^a_{[I} \hat{e}^b_{J]} \;(\partial_a e_{bK})
+\frac{1}{N}\; \hat{e}^a_{[I}\; m_{J]}\;\{({\cal L}_{\vec{N}} e_K)_a
-(N_{,a}\;m_K+N\;(\partial_a m_K)])\}
-(J\leftrightarrow K)+(K\leftrightarrow I)
\ea
where we used $e_t^I=N^a e_a^I-N m^I,\;m_I=N e^t_I$. 

Setting $\omega_I:=[\ln(N)]_{,a}\; \hat{e}^a_I$ we collect the terms 
proportional to derivatives of the lapse function in $L_F^S(1)$ to be 
\ba \label{3.50}
&&
-\frac{i}{2}\; \det(e)\;[\psi^\dagger \tilde{\sigma}^I \tau_l\psi
(-\epsilon^{0lJK}/2+i\eta^{0[J}\;\eta^{K]l})-c.c.)
\{\omega_{[I} m_{J]} m_K-\omega_{[I} m_{K]} m_J+\omega_{[K} m_{J]} m_I\}
\nonumber\\
&=&
-\frac{i}{4}\det(e)[\psi^\dagger \tilde{\sigma}^I \tau_l\psi
(-\epsilon^{0lJK}/2+i\eta^{0[J}\;\eta^{K]l})-c.c.)\times
\nonumber\\
&& \{
(\omega_I m_J-\omega_J m_I) m_K
-(\omega_I m_K-\omega_K m_I) m_J
-(\omega_J m_K-\omega_K m_J) m_I\}
\nonumber\\
&=&
i\;\det(e)[\psi^\dagger \tilde{\sigma}^I \tau_l\psi
(-\epsilon^{0lJK}/2+i\eta^{0[J}\;\eta^{K]l})-c.c.)\;
\omega_{[J} m_{K]} m_I
\nonumber\\
&=&
i\;\det(e)[\psi^\dagger \tilde{\sigma}^I \tau_l\psi
(-\epsilon^{ljk}/2 \omega_j m_k+i\omega^{[0}\;m^{l]})-c.c.)\;
m_I
\nonumber\\
&=&
i\;\det(e)\{-\epsilon^{jkl}/2\;\omega_j\; m_k\;
\psi^\dagger (\tilde{\sigma}^I \tau_l +\tau_l\tilde{\sigma}^I)\psi
+i\omega^{[0}\;m^{l]}\;\psi^\dagger [\tilde{\sigma}^I, \tau_l]\psi\}\;m_I
\nonumber\\
&=&
i\;\det(e)\{\frac{i}{2}\epsilon^{jkl}\;\omega_j\; m_k\;
[m_0 F_l+m_l \psi^\dagger\psi]
+\frac{1}{2}\omega^{[0}\;m^{k]}\;m^j\;
\psi^\dagger [\sigma_j, \sigma_k]\psi\}
\nonumber\\
&=&
i\;\det(e)\{-\frac{i}{2}\epsilon^{jkl}\;\omega_j\; m_k\;m^0\;F_l
+\frac{i}{2}(\omega^0\;m^k-\omega^k m^0)\;m^j\;\epsilon_{jkl} \; F_l\}
\nonumber\\
&=& 0
\ea
where we have again abbreviated $F_l=\psi^\dagger\sigma_l \psi$.

Thus as expected the lapse function does not appear with spatial 
derivatives in the Hamiltonian. Accordingly, (\ref{3.49}) simplifies to 
\be \label{3.52}
\Gamma'_{IJK}=
\hat{e}^a_{[I} \hat{e}^b_{J]} \;(\partial_a e_{bK})
-\frac{1}{N}\; \hat{e}^a_{[I}\; m_{J]}\;\{({\cal L}_{\vec{N}} e_K)_a
+ N\;(\partial_a m_K)\}
-(J\leftrightarrow K)+(K\leftrightarrow I)
\ee
The third term in (\ref{3.52}) is linear in derivatives of $m_K$ and 
is thus at least linear in $m_j$ or its spatial derivatives (remembering 
$m_0^2=1+\vec{m}^2$).

Next from (\ref{3.47})
recalling $h^2=m_I \tilde{\sigma}^I$ and setting 
$\tilde{\psi}=[\det(q)]^{1/4}\psi,\; \hat{\psi}=h\tilde{\psi}$
\ba \label{3.53}
L_F^S(22) &=& \frac{i}{2}\;N^a\;\det(e)\; 
\{e^t_I\psi^\dagger\tilde{\sigma}^I\;\partial_a\psi-c.c.\}
=
\frac{i}{2}\;N^a\; 
\{\tilde{\psi}^\dagger \; h^2\;\partial_a\tilde{\psi}-c.c.\}
\nonumber\\
&=&  
\frac{i}{2}\;N^a\; 
\{\hat{\psi}^\dagger \partial_a\hat{\psi}-c.c.\}
+\frac{i}{2}\;N^a\;\hat{\psi}^\dagger\;[h^{-1},\partial_a h]\;\hat{\psi} 
\ea
The second term in (\ref{3.53}) is linear in the derivatives of $m_I$ and 
is thus at least linear in the $m_{j,a}$ (remembering 
$\sqrt{2(m_0+1)}h=(m_0+1) 1_2+m^j \sigma_j$ and $m_0^2=1+\vec{m}^2$). Using
the definition of $[\hat{P}_F]^a_I$ it may be written by the very same 
calculation that leads to the definition of $[\hat{P}_F]^a_I$
\be \label{3.52a}
-[\hat{P}_F]^a_I\; [{\cal L}_{\vec{N}} e^I]_a
\ee
where $[\hat{P}_F]^a_I e_b^I=0$ was used. 

The first term in (\ref{3.53})
can be written
\be \label{3.54}
\frac{i}{2} \{\hat{\psi}^\dagger [{\cal L}_{\vec{N}} \hat{\psi}]-c.c\}
\ee
where
\be \label{3.55}
{\cal L}_{\vec{N}} \hat{\psi}=N^a\; \partial_a \psi+\frac{1}{2}\; N^a_{,a} 
\hat{\psi}
\ee
is the Lie derivative of a scalar half density. 

We may summarise our findings in the following formula for the full fermionic
Lagrangian
\be \label{3.55a}
L_F=\hat{\Theta}_F+[P_F]^a_I\;[e^T]_a^I
+\frac{i}{2}(\hat{\psi}^\dagger({\cal L}_{\vec{N}}\hat{\psi})-c.c)
-\frac{i}{2}\;N\; \hat{e}^a_I \;(\tilde{\psi}^\dagger \tilde{\sigma}^I
\nabla_a^{H(L)} \tilde{\psi}-c.c.)
\ee
where we used that 
\be \label{3.55b}
J^{ta}_K=N\;e^t_{[I}\; e^a_{J]}\;\hat{J}^{IJ}\;_K
=m_{[I} \;\hat{e}^a_{J]}\;\hat{J}^{IJ}\;_K
\ee
and
\ba \label{3.55c}
[e^T]_a^I &=& \dot{e}_a^I-[{\cal L}_{\vec{N}} e^I]_a,\;
\hat{e}^a_I\;\Gamma_a^{H(L)}
=\Gamma^H_{IJK}\; \tau^{(L)JK},\;
\tau^{(L)JK}=\tau_l(-\epsilon^{0lJK}/2+i\eta^{0[J}\eta^{K]l}),\;
\nonumber\\
\Gamma^H_{IJK} &=&
\hat{e}^a_{[I}\;\hat{e}^b_{K]} (\partial_a e_{bK})
+m_{[I}\;\hat{e}^a_{K]} (\partial_a m_K)
-(J\leftrightarrow K)
+(I\leftrightarrow K)
\ea
The reason for the superscript $H$ will become clear momentarily.

Next we note that 
\be \label{3.55d}
K_{ab}=\frac{1}{2N}(\dot{q}-{\cal L}_{\vec{N}} q)_{ab}
=\frac{1}{N}\;e_{(a I}\;(\dot{e}^I-{\cal L}_{\vec{N}} e^I)_{b)}
=\frac{1}{N}\;e_{(a I}\;(e^T)^I_{b)}
\ee
Then 
\ba \label{3.55e}
H 
&=& P^\mu_I \;\dot{e}_\mu^I
-\frac{i}{2}(\hat{\psi}^\dagger \;\dot{\hat{\psi}}-c.c.)
-L
\nonumber\\
&=& P^t_I \;\dot{e}_t^I
+P^a_I \;[e^T]_a^I+P^a_I\; [{\cal L}_{\vec{N}} e^I]_a
-\frac{i}{2}(\hat{\psi}^\dagger \;\dot{\hat{\psi}}-c.c.)
-L
\nonumber\\
&=& P^t_I \;\dot{e}_t^I
+(P^a_I-[P_F]^a_I) \;[e^T]_a^I+P^a_I\; [{\cal L}_{\vec{N}} e^I]_a
-\frac{i}{2}(\hat{\psi}^\dagger \;[{\cal L}_{\vec{N}} \hat{\psi}]-c.c.)
\nonumber\\
&&-N\sqrt{\det(q)}[K_{ab} \;K^{ab}-K^2+R[q]]
+\frac{i}{2}\; N\; \hat{e}^a_I\;
(\tilde{\psi}^\dagger\tilde{\sigma}^I\;  \;
\nabla^{H(L)}_a \tilde{\psi}-c.c.)-N\; V
\ea
We now must solve $[P_G]^a_I:=P^a_I-[P_F]^a_I=2 P^{ab} e_b^I$ i.e.
$P^{ab}=\frac{1}{2}[P_G]^{(a}_I e^{b)I}$ 
for $[e^T]_a^I$ using
(\ref{3.55d}) where $P^{ab}$ is just 
an abbreviation for $\sqrt{\det(q)}[K^{ab}-q^{ab} K]$ (all indices raised with 
$q^{ab}$). We have 
\ba \label{3.55f}
[P_G]^a_I\; [e^T]_a^I
&=&[P_G]^a_J\; e^{\mu J}\; e_{\mu I}\; [e^T]_a^I
=B^a\; e_{t I}\; [e^T]_a^I+R^{ab} e_{bI} [e^T]_a^I
+2 \;P^{ab} e_{bI} [e^T]_a^I
\nonumber\\
&=& B^a\; e_{t I}\; [e^T]_a^I+R^{ab} e_{bI} [e^T]_a^I
+2N \;P^{ab} K_{ab}
\ea
Interpreting $e_t^I$ as a spatial scalar so that ${\cal L}_{\vec{N}} e_t^I
=N^a \partial_a e_t^I$ we find the final result after expressing $B^a, R^{ab}$
in terms of $G_{IJ}$ and collecting velocity components that cannot be 
solved for into Lagrange multipliers $u,v$ 
\ba \label{3.55g}
H &=& P^t_I\; u^I+G_{IJ}\; v^{IJ}+P^\mu_I\;[{\cal L}_{\vec{N}} e^I]_\mu
-\frac{i}{2}(\hat{\psi}^\dagger ({\cal L}_{\vec{N}}\hat{\psi})-c.c.)
\nonumber\\
&& + N\;\{\frac{1}{\sqrt{\det(q)}}(P^{ab} P_{ab}-\frac{1}{2} P^2)-\sqrt{\det(q)}\; R[q]
-\frac{i}{2}\; \hat{e}^a_I\;(
+\frac{i}{2}(\tilde{\psi}^\dagger\tilde{\sigma}^I\;  \;
\nabla^{H(L)}_a \tilde{\psi}-c.c.)+\hat{V}
\}
\ea
Here the mass term $\hat{V}:=\sqrt{\det(q)}\;V$ 
where $V$ is given in terms 
of $\psi,\chi$ is to be expressed in terms of 
the fields $\hat{\psi},\hat{\chi}$. To that end note that a right chiral 
spinor $\chi$ has a time derivative term 
\be \label{3.55h}
-i/2\;\det(e)\; e^t_I\;(\chi^\dagger \underset{\sim}{\sigma}^I \dot{\chi}-c.c.)
=i/2\;(\tilde{\chi}^\dagger h^{-2} \dot{\tilde{\chi}}-c.c.),\;\;
\tilde{\chi}=[\det(q)]^{1/4}\; \chi
\ee
which differs from the time derivative term for the left chiral field 
by the substitution $h\to h^{-1}$ whence $\hat{\chi}=h^{-1}\tilde{\chi}$. 
It follows using $h=h^\dagger,\; \det(h)=1$
\be \label{3.55i}
\sqrt{\det(q)} \chi^\dagger \psi
=\tilde{\chi}^\dagger \tilde{\psi}
=\hat{\chi}^\dagger \hat{\psi},\;\;
\sqrt{\det(q)} \psi^T\epsilon \psi
=\tilde{\psi}^T\epsilon \tilde{\psi}
=\hat{\psi}^T\epsilon \hat{\psi}
\ee
where $\epsilon^{-1} \sigma_j \epsilon=-\sigma_j^T$ was used.
Thus $\hat{V}$ is simply obtained from $V$ be subsituting the non-canonical 
fields $\psi,\chi$ by the canonical ones $\hat{\psi},\hat{\chi}$ and dropping the factor 
$\sqrt{\det(q)}$.

\subsection{Hybrid connection}
\label{s3.5}

Note that in the Hamiltonian (\ref{3.55g}) we did not rewrite all occurrences 
of the fermions in terms of the canonical fields $\hat{\psi}$ etc. but kept
$\tilde{\psi}$ in the term proportional to the lapse function $N$. The 
reason is that $\tilde{\psi}=[\det(q)]^{1/4}\psi$ still transforms just like 
$\psi$ under Lorentz transformations. Thus, if we can show that 
$\nabla_a^{H(L)}$ defines a Lorentz connection, the term proportional to 
$N$ in the hamiltonian is still manifestly Lorentz invariant, despite the
fact that we disassembled the original invariant Lagrangian into various 
temporal and spatial contributions. 

To that end, we define the {\it hybrid connection} \cite{13}
$[\Gamma^H]_a\;^{JK}$ as the spatial
Lorentz connection that solves
\be \label{3.61b}
\nabla^H_a e_b^I:=\partial_a e_b^I-\hat{\Gamma}_{ab}^c\; e_c^I
+[\hat{\Gamma}^H]_a\;^{IJ}\; e_{bJ}=0
\ee
where $\hat{\Gamma}^c_{ab}$ is the Christoffel symbol constructed from 
$q_{ab}$. The hybrid connection can be defined in any dimension and although 
these are 
$D^2(D+1)$ equations for $D^2(D+1)/2$ unknowns $[\Gamma^H]_a\;^{IJ}$ 
precisely $D^2(D+1)/2$ are automatically satisfied. To see this we project
the index $I$ into the direction $e_{cI}$ and $m_I$ respectively and find
\be \label{3.61c}
[\Gamma^H]_a^{IJ} e_{bI} e_{cJ}=[\nabla^{H\prime}_a e_b^I] e_{cI}=:
\gamma_{abc},\;
[\Gamma^H]_a^{IJ} e_{bI} m_J=[\nabla^{H\prime}_a e_b^I] m_I
=[\partial_a e_b^I] m_I=:\gamma_{ab}
\ee
where $\nabla^{H\prime}_a$ is $\nabla^H_a$ restricted to tensor indices.
The two sets of equations (\ref{3.61c}) are $D^2(D-1)/2$ and $D^2$ 
in number respectively due to $[\Gamma^H]_a\;^{IJ}=-\Gamma_a^{JI}$ 
and they would 
be 
contradictory if $\gamma_{a(bc)}$ would be non-zero. However,
$\gamma_{a(bc)}=\frac{1}{2} \nabla^{H\prime}_a q_{bc}=0$ by definition of 
$\nabla^{H\prime}$.
We can therefore decompose, using the identity $\hat{e}^{aI} e_{aJ}
=\delta^I_J+m^I m_J$
\be \label{3.61d}
[\Gamma^H]_a^{IJ}=\gamma_{abc}\; \hat{e}^{bI}\;\hat{e}^{cJ}
-2\gamma_{ab}\; \hat{e}^{b[I} \; m^{J]}
\ee
We are interested in the combination $\hat{e}^{aK} [\Gamma^H]_a\;^{IJ}$
because we will relate it to the fermionic term appearing 
proportional to $N$ in the Hamiltonian $H$. We 
compute by expanding the Christoffel symbol in terms of 
$q_{ab,c}=2e_{(a I}\;e^I_{b),c}$
\ba \label{3.61e}
&& \hat{e}^{aK}\gamma_{abc}\; \hat{e}^{bI}\;\hat{e}^{cJ}
=[\hat{e}^{aK}\;\hat{e}^{bI}\;\hat{e}^{cJ} 
-\hat{e}^{aK}\;\hat{e}^{bJ}\;\hat{e}^{cI} 
-\hat{e}^{aI}\;\hat{e}^{bJ}\;\hat{e}^{cK}] 
e_{cL} \partial_{[a}\;e_{b]}^L
\\
&=& 
\hat{e}^{aK}\;\hat{e}^{bI}\;\partial_{[a}\;e_{b]}^J
-\hat{e}^{aK}\;\hat{e}^{bJ}\;\partial_{[a}\;e_{b]}^I
-\hat{e}^{aI}\;\hat{e}^{bJ}\;\partial_{[a}\;e_{b]}^K
+
[\hat{e}^{aK}\;\hat{e}^{bI}\;m^J
-\hat{e}^{aK}\;\hat{e}^{bJ}\;m^I
-\hat{e}^{aI}\;\hat{e}^{bJ}\;m^K]\; \gamma_{[ab]}
\nonumber
\ea
Thus using $\gamma_{ab}=-e_b^I m_{I,a}$ and $m_L m^L_{,a}=0$
\ba \label{3.61e1}
&&\hat{e}^{aK}\;[\Gamma^H]_a\;^{IJ}
=
\hat{e}^{a[K}\;\hat{e}^{bI]}\;\partial_{a}\;e_{b}^J
-\hat{e}^{a[K}\;\hat{e}^{bJ]}\;\partial_{a}\;e_{b}^I
-\hat{e}^{a[I}\;\hat{e}^{bJ]}\;\partial_{a}\;e_{b}^K
\nonumber\\
&& +m^{[K}\; \hat{e}^{aI]}\; m^J_{,a}
-m^{[K}\; \hat{e}^{aJ]}\; m^I_{,a}
-m^{[I}\; \hat{e}^{aJ]}\; m^K_{,a}
\ea
which is precisely the expression appearing in the fermionic contribution 
to the term proportional to $N$ in $H$.

The consequence of this observation is that by virtue of the definition
(\ref{3.61b}) the connection $\Gamma^H$ is a spatial Lorentz connection 
and thus $\nabla^H_a \tilde{\psi}$ transforms like $\tilde{\psi}$ whence 
by construction the entire contribution to the term proportional to $N$
in $H$ is manifestly Lorentz invariant.

\subsection{The Poisson algebra of Lorentz Gauss constraints}
\label{s3.6}

An interesting issue with Lorentz invariance is the following:
On flat space, Lorentz invariance is a global notion rather than a local 
one. The corresponding generator of Lorentz transformations written in 
terms of bi-spinors $\Psi=\psi\oplus \chi$ contains the term 
$G^{IJ}_F=\frac{i}{8}\int\;d^3x\; 
\Psi^\dagger [\gamma^I,\gamma^J]\Psi$ where $\gamma^I$ are 
the Dirac matrices. In flat space, $\Psi$ is a canonical field and thus 
the boost piece $G_F^{0j}$ is not real valued. Since only real valued 
functions correspond to observables, this at first appears to present a 
problem. The resolution of the problem lies in the fact that global Lorentz 
invariance requires to add to this ``spin'' piece $G^{IJ}_F$ also an orbital
piece $G^{IJ}_O=2 x^{[I} P^{J]}$ where $P^I$ is the global energy momentum 
$P^I=\int\; d^3x\; T^{0I}$ and where $T^{IJ}$ is the energy momentum tensor.
This is because global Lorentz invariance is only obtained by simultaneously
transforming the field representation index and the field spacetime point
at which it is evaluated. Only the total 
Noether charge $G^{IJ}=G^{IJ}_O+G^{IJ}_F$ is observable and indeed 
is promoted to a self-adjoint operator for QFT on Minkowski space. The 
mathematical reason for this effect is that 
the Lorentz group is not compact and not Abelian, thus it does not have finite 
dimensional non-trivial unitary representations. The way this no-go theorem is 
implemented in QFT on Minkowski space 
is by considering the infinite dimensional representation 
defined by the corresponding Fock representation (Wigner analysis, e.g.
\cite{21}).

We are here in a quite different situation: Our Lorentz invariance is 
not global but local. In particular, local Lorentz transformations 
of the fields does not involve transforming the point at which they are 
evaluated. Therefore there is no orbital piece $G^{IJ}_O$ that would be 
produced by the Noether method. Instead, the field content had to be 
extended in order to achieve local Lorentz invariance and now involves also 
the tetrad field $e^\mu_I$ next to the (bi-)spinor $\Psi$ and only 
non-linear combinations of both can give rise to locally Lorentz invariant
expressions. The Noether method now yields $G^{IJ}=G^{IJ}_G+G^{IJ}_F$ where
$G^{IJ}_F,  G^{IJ}_G$ are the gravitational and the fermionic contributions
respectively. Since the gravitational contribution is real valued, 
also $G^{IJ}_F$ should be real valued in order that $G^{IJ}$ be observable. 
Therefore $G^{IJ}_F$ cannot simply be a tetrad valued generalisation 
of the flat space expression. Indeed, we will see that the flat space limit 
of $G^{0j}_F$ vanishes. It transpires once again 
that global and local Lorentz 
invariance are quite different notions,
Note that the above no-go theorem is again 
implemented because representations on local fields are automatically 
infinite dimensional. Also we must pay attention to the fact that 
$\Psi$ is no longer a canonical field as we have seen. 

Equivalent to the Noether method is of course our canonical analysis which 
yields directly the local Lorentz generators 
\be \label{3.62}
G_{IJ}=G^G_{IJ}+G^F_{IJ},\;
G^G_{IJ}=2 e_{\mu[I} P^\mu_{J]},\;
G^F_{IJ}=-2 e_{\mu[I} [P_F]^\mu_{J]},\;
\ee
and split 
\be \label{3.63}
B_j^G=G^G_{0j},\;R^G_j=\epsilon^{kjl} G^G_{kl}/2,\;  
B_j^F=G^F_{0j},\;R^F_j=\epsilon^{kjl} G^F_{kl}/2,\;  
\ee
Then, we quickly verify with the exact relations
\be \label{3.63a}
B^G_j=e_{\mu 0} P^\mu_j-e_{\mu j} P^\mu_0,\;
R^G_j=\epsilon^{kjl} e_\mu^k P^\mu_l
\ee
that
\be \label{3.64}
\{B^G_j,B^G_k\}=-\epsilon_{jkl} \; R^G_l,\;\;
\{R^G_j,B^G_k\}=\epsilon_{jkl} \; B^G_l,\;\;
\{R^G_j,R^G_k\}=\epsilon_{jkl} \; R^G_l,\;\;
\ee
where we used the conventions 
\be \label{3.64a}
\{P^\mu_I,e_\nu^J\}=\delta^\mu_\nu\; \delta_I^J
\ee
This shows that $B^G, R^G$ generate boosts and rotations respectively
on the geometric variables.

As the fermionic contributions $B^F_j,\; R^F_j$ not only depend on 
$\hat{\psi},\hat{\psi}^\ast$ with which $B^G_j, R^G_j$ have vanishing brackets
but also on $m_I=g^{t\mu}\;e_{\mu I}/\sqrt{-g^{tt}}$ we need, using the Lorentz 
invariance of $g^{\mu\nu}$ 
\ba \label{3.65}
\{B^G_j, m_k\} &=&
\frac{g^{t\mu}}{\sqrt{-g^{tt}}}\;\{B^G_j,e_\mu^k\} 
=\delta_{jk} \frac{g^{t\mu}}{\sqrt{-g^{tt}}}\;e_{\mu 0}=\delta_{jk} m_0 
\nonumber\\
\{B^G_j, m_0\} &=&
-\frac{g^{t\mu}}{\sqrt{-g^{tt}}}\;\{B^G_j,e_\mu^0\} 
=\frac{g^{t\mu}}{\sqrt{-g^{tt}}}\;e_{\mu j}=m_j 
\nonumber\\
\{R^G_j, m_k\} &=&
\frac{g^{t\mu}}{\sqrt{-g^{tt}}}\;\epsilon_{mjn}\{e_{\nu m} P^\nu_n,e_\mu^k\} 
=\epsilon_{mjk} \frac{g^{t\mu}}{\sqrt{-g^{tt}}}\;e_{\mu m}=
\epsilon_{jkl} m_l
\nonumber\\
\{R^G_j, m_0\} &=&
-\frac{g^{t\mu}}{\sqrt{-g^{tt}}}\;\epsilon_{mjn}\{e_{\nu m} P^\nu_n,e_\mu^0\} 
=0
\ea
These relations are consistent with the condition $m_0^2=1+\vec{m}^2$. 

Next we compute
\ba \label{3.66} 
G^F_{IJ} &=& 
-2\;e_{\mu[I} \; [P_F]^\mu_{J]} 
=-2\;e_{\mu[I} \; (\hat{J}^{t\mu}_{J]}+[\hat{P}_F]^\mu_{J]}) 
\nonumber\\
e_{\mu[I}\;[\hat{P}_F]^\mu_{J]}
&=& \frac{1}{2 M_0}\epsilon_{mkl}\; m^m\; \delta^k_{[I} \hat{F}_l \; m_{J]}
\nonumber\\
e_{\mu[I}\;\hat{J}^{t\mu}_{J]}
&=& e_{\mu[I}\;e^{t K} \; e^{\mu L} \hat{J}_{KL J]}
= e^{t K} \; \hat{J}_{K[I J]}
\nonumber\\
&=& \frac{1}{2} \; e^{t K} \; (
J_{KIJ}-J_{IKJ}-J_{J KI}
-J_{KJI}+J_{JKI}+J_{I KJ})
= e^{t K} \; J_{KIJ}
\nonumber\\
&=& -\frac{i}{2}\; e^{t K}\;\det(e)\; [\psi^\dagger \tilde{\sigma}^K \tau_l \psi 
(-\epsilon^{0l}\;_{IJ}/2+i\delta^0_{[I}\delta^l_{J]})-c.c.]
\nonumber\\
&=& -\frac{i}{2}\; [\tilde{\psi}^\dagger h^2 \tau_l \tilde{\psi} 
(-\epsilon^{0l}\;_{IJ}/2+i\delta^0_{[I}\delta^l_{J]})-c.c.]
\nonumber\\
&=& -\frac{i}{2}\; [\hat{\psi}^\dagger h \tau_l h^{-1}\hat{\psi} 
(-\epsilon^{0l}\;_{IJ}/2+i\delta^0_{[I}\delta^l_{J]})-c.c.]
\nonumber\\
&=& -\frac{i}{2}\; [\frac{i}{4}\epsilon^{0l}\;_{IJ} 
\hat{\psi}^\dagger(h \sigma_l h^{-1}+h^{-1} \sigma_l h)\hat{\psi} 
+\frac{1}{2}\;\delta^0_{[I}\delta^l_{J]}
\hat{\psi}^\dagger(h \sigma_l h^{-1}-h^{-1} \sigma_l h)\hat{\psi}]
\nonumber\\
&=& -\frac{i}{2}\;\frac{1}{2M_0}\;\hat{\psi}^\dagger 
[\frac{i}{4}\epsilon^{0l}\;_{IJ} \;
((M_0+M)\sigma_l (M_0-M)+(M_0-M) \sigma_l (M_0+M))
\nonumber\\
&& +\frac{1}{2}\;\delta^0_{[I}\delta^l_{J]}\;
((M_0+M)\sigma_l (M_0-M)-(M_0-M) \sigma_l (M_0+M))
]\hat{\psi}
\nonumber\\
&=& -\frac{i}{2}\;\frac{1}{2 M_0}\;\hat{\psi}^\dagger 
[\frac{i}{2}\epsilon^{0l}\;_{IJ} \;
(M_0^2\; \sigma_l-M\sigma_l M)
+\frac{1}{2}\;\delta^0_{[I}\delta^l_{J]}\;
2\; M_0[M,\sigma_l]]\hat{\psi}
\nonumber\\
&=& -\frac{i}{2}\;\frac{1}{2 M_0}\;\hat{\psi}^\dagger 
[\frac{i}{2}\epsilon^{0l}\;_{IJ} \;
([M_0^2+\vec{m}^2]\sigma_l-2 m_l M)
+2i\;\delta^0_{[I}\delta^l_{J]}\;
M_0\epsilon_{mln} m_m \sigma_n]\hat{\psi}
\nonumber\\
&=& -\frac{i}{2}\;\frac{1}{2 M_0}\;\hat{\psi}^\dagger 
[i\epsilon^{0l}\;_{IJ} \;
(m_0\;M_0\sigma_l-m_l M)
+2i\;\delta^0_{[I}\delta^l_{J]}\;
M_0\epsilon_{mln} m_m \sigma_n]\hat{\psi}
\nonumber\\
B^F_j &=& 2(
\frac{1}{4}\epsilon_{jkl}\; m^k\; \hat{F}_l 
-\frac{1}{4 M_0}\epsilon_{jkl}\; m^k\; \hat{F}_l \; m_0)
\nonumber\\
& = & \frac{1}{2M_0} \; \epsilon_{jkl}\; m^k\; \hat{F}_l
\nonumber\\
R^F_k &=& 
2\epsilon^{ikj}/2\;(-\frac{1}{4 M_0}\epsilon_{lij}(m_0 M_0 
\hat{F}_l-m_l \hat{\psi}^\dagger M\hat{\psi})
-\frac{1}{2 M_0}\epsilon_{mkl}\; m^m\; \delta^k_{[i} \hat{F}_l \; m_{j]})
\nonumber\\
&=& 
-\epsilon^{ijk}\;(-\frac{1}{4 M_0}\epsilon_{lij}(m_0 M_0 
\hat{F}_l-m_l \hat{\psi}^\dagger M\hat{\psi})
-\frac{1}{2 M_0}\epsilon_{mil}\; m^m\; \hat{F}_l \; m_j)
\nonumber\\
&=& [
(\frac{1}{2 M_0}(m_0 M_0 
\hat{F}_k-m_k \hat{\psi}^\dagger M\hat{\psi})
+\frac{1}{2 M_0}[m_k m^l \hat{F}_l-\vec{m}^2 \hat{F}_k])]
\nonumber\\
&=& \frac{1}{2 M_0}\;[m_0 M_0 -\vec{m}^2]\;\hat{F}_l 
=\frac{1}{2}\;\hat{F}_l 
\ea
where we have set $M_0=(m_0+1)1_2,\; M=m^j \sigma_j$
and $\hat{F}_l=\hat{\psi}^\dagger \sigma_l\hat{\psi}$. We see that 
the exact expressions for $B^F_j, R^F_j$ take the form  
\be \label{3.67}
B^F_j=\frac{1}{2M_0} \epsilon_{jkl}\; m^k\;\hat{F}_l,\;\;
R^F_j=\frac{1}{2} \hat{F}_j
\ee
which are manifestly real valued as expected. Note that $B^F_j=0$ in 
the time gauge $m_j=0$ and in particular in flat space.

To compute the total Poisson algebra among the $B_j, G_j$ we need 
\ba \label{3.68}
&&\{\hat{F}_j(x),\hat{F}_k(y)\}:=-i[\hat{F}_j,\hat{F}_k]
\nonumber\\
&=& -i\sum_{A,B,C,D}\; 
[\sigma_j]_{AB}\; [\sigma_k]_{CD}\;
(\hat{\psi}_A^\ast(x)\;[\hat{\psi}_B(x),\hat{\psi}_C^\ast(y)\hat{\psi}_D(y)]
+[\hat{\psi}_A^\ast(x),\hat{\psi}_C^\ast(y)\hat{\psi}_D(y)]\;\hat{\psi}_B(x))
\nonumber\\
&=&-i \sum_{A,B,C,D}\; 
[\sigma_j]_{AB}\; [\sigma_k]_{CD}\;\delta(x,y)\;
(\delta_{BC}\;\hat{\psi}_A^\ast(x)\;\hat{\psi}_D(y)
-\delta_{AD}\; \hat{\psi}_C^\ast(y)\;\hat{\psi}_B(x))
\nonumber\\
&=& -i \hat{\psi}^\dagger(x)[\sigma_j,\sigma_k]\hat{\psi}(x)\;\delta(x,y)
=2 \delta(x,y)\; \epsilon_{jkl}\; \hat{F}_l(x)
\ea
where we have made use of the algebraic identities
\be \label{3.69a}
[AB,C]=A[B,C]+[A,C]B,\;\;[A,BC]=[A,B]_+ C - B [A,C]_+
\ee
and the CAR. 

We now compute the exact Poisson algebra of the Gauss constraints
$G_{IJ}$ and show that it yields an exact anti representation of the 
Lorentz algebra. We do not display the $\delta$ distributions for simplicity
as all terms are ultra-local and we make frequent use of identities 
such as $\epsilon_{jkl}\epsilon_{jrs}=2\delta_{k[r}\delta_{s]l}$ and 
$2a_{[j} b_{k]}=\epsilon_{jkl} \epsilon^{lrs} a_r b_s$ and
$m^I m_I=-1$ as well as (\ref{3.64}), (\ref{3.65})
\ba \label{3.68a1}
\{R_j,R_k\} &=& 
\{R^G_j,R^G_k\}+\{R^F_j,R^F_k\}
=\epsilon_{jkl}\;[R^G_l+\frac{1}{2} \hat{F}_l]=\epsilon_{jkl} \; R_l
\nonumber\\
\{R_j,B_k\} &=& 
\{R^G_j,B^G_k\}
+\{R^G_j,B^F_k\}
+\{R^F_j,B^F_k\}
\nonumber\\
&=& \epsilon_{jkl} B^G_l+\frac{1}{2M_0} \epsilon_{krs}\;\hat{F}_s 
\{R^G_j,m_r\}+\frac{1}{4 M_0}\epsilon_{krs}\;m_r\; \{\hat{F}_j,\hat{F}_s\}
\nonumber\\
&=& \epsilon_{jkl} B^G_l+\frac{1}{2M_0} \epsilon_{krs}\;\hat{F}_s 
\epsilon_{jrt} m_t+\frac{1}{2 M_0}\epsilon_{krs}\;m_r\;\epsilon_{jst}\hat{F}_t
\nonumber\\
&=& \epsilon_{jkl} B_l
\nonumber\\
\{B_j,B_k\} &=& 
\{B^G_j,B^G_k\}
+\{B^G_j,B^F_k\}
-\{B^G_k,B^F_j\}
+\{B^F_j,B^F_k\}
\nonumber\\
&=& -\epsilon_{jkl} R^G_l+\epsilon_{rl[k}
\{B^G_{j]},\frac{m_r}{M_0}\}\; \hat{F}_l
+\frac{1}{4 M_0^2} \epsilon_{jmn} \epsilon_{krs}\; m_m\; m_r 
\{\hat{F}_n,\hat{F}_s\}
\nonumber\\
&=& -\epsilon_{jkl} R^G_l+\epsilon_{rl[k}\;
(\frac{m_0}{M_0}\delta_{j]r}-\frac{m_{j]} m_r}{M_0^2})\;
\hat{F}_l
+\frac{1}{2 M_0^2} \epsilon_{jmn} \epsilon_{krs}\; m_m\; m_r\;
\epsilon_{nsl} \hat{F}_l
\nonumber\\
&=& -\epsilon_{jkl} R^G_l-\frac{1}{2 M_0^2}\;(2\;m_0 \;M_0-\vec{m}^2)\;
\epsilon_{jkl}\; \hat{F}_l 
=-\epsilon_{jkl} \; R_l
\ea
where in the first and second relation we used that 
$R^F_j$ does not depend on the 
tetrad, in the second we used that $R^G_j$ does not act on $m_0,M_0$. 

We finish this subsection by convincing ourselves that the transformation 
generated by $R_j,B_j$ on the canonical fermion fields $\hat{\psi}$ is 
compatible with the Lagrangian transformation of the original field $\psi$
or $\tilde{\psi}=[\det(q)]^{1/4}\psi$ under rotations and boosts respectively,
that is 
\be \label{3.68a}
\delta_\alpha \tilde{\psi}:=\{\alpha^j R_j,\tilde{\psi}\}=\alpha^j \tau_j 
\tilde{\psi},\;\; 
\delta_\beta \tilde{\psi}:=\{\beta^j B_j,\tilde{\psi}\}=i\;\beta^j \tau_j 
\tilde{\psi}
\ee
The strategy for showing this is obvious: we write 
$\tilde{\psi}=h^{-1}\;\hat{\psi}$ and use 
\be \label{3.68b}
\{\hat{F}_j,\hat{\psi}_A\}
=-i [\hat{F}_j,\hat{\psi}_A]
=i [\hat{\psi}_B^\ast,\hat{\psi}_A]_+\; (\sigma_j \hat{\psi})_B
=i (\sigma_j \psi)_A=-2 (\tau_j \hat{\psi})_A
\ee
This implies that 
$\delta_\alpha \hat{\psi}=\alpha^j\tau_j \hat{\psi}$
like for rotations of the non-canonical field while
$\delta_\beta \hat{\psi}=\frac{1}{M_0}\epsilon_{jkl}
\beta^j m^k \tau_l \hat{\psi}$ is very different from the boost of
the canonical field. Now using this and $\delta\tilde{\psi}
=[\delta h^{-1}] h\; \tilde{\psi}+h^{-1} \delta\hat{\psi}$ with 
$h^{-1}=\frac{1}{\sqrt{2 M_0}}(M_0 1_2-m^j \sigma_j)$ the transformation
law (\ref{3.68a}) can indeed be verified using the same elementary 
manipulations that were used in (\ref{3.68}) as well as the algebra auf 
Pauli matrices.

The relations (\ref{3.68a}) together with the manifest invariance of the 
hybrid connection establish the proof that the contribution to the 
Hamiltonian $H$ proportional to $N$ has vanishing Poisson brackets with 
the full Lorentz generators $R_j, B_j$.

\subsection{Stability analysis (Dirac algorithm)}
\label{s3.7}

~\\
{\bf Stability of primary constraint $P^t_I$}\\ 
\\
We have 
\be \label{3.61a1}
\{P^t_I,P^t_J\}=0,\;\;
\{P^t_I,G_{JK}\}=\{P^t_I,2\;e_{\mu[J} P^\mu_{K]}\}
=2\eta_{I[J} P^t_{K]}
\ee
The remainder $H-u^I\; P^t_I-v^{IJ}\; G_{IJ}$ of the Hamiltonian 
depends on $e_t^I$ only via $N,N^a$ as all other terms are written just 
in terms of $e_a^I, P^a_I,\hat{\psi},\;\hat{\psi}^\ast$ with which 
$P^t_I$ has vanishing Poisson brackets (note that $m_I$ also depends on 
$e_a^I$ only). From $e_t^I=N^a e_a^I-N m^I$ we invert 
$N=m_I e_t^I, \; N^a=\hat{e}^a_I\; e_t^I$ so that 
$\{P^t_I,N\}=m_I,\;\{P^t_I,N^a\}=\hat{e}^a_I$. It follows that the stability
of $P^t_I$ enforces the {\it secondary constraints}
\ba \label{3.61}
C_a &=& P^\mu_I (\partial_a e_\mu^I)-\partial_b (P^b_I e_a^I)
-\frac{i}{2}(\hat{\psi}^\dagger \partial_a\psi-c.c)
\nonumber\\
C &=&
\frac{1}{\sqrt{\det(q)}}[P^{ab} P_{ab}-P^2/2]
-\sqrt{\det(q)}\; R[q]
+\frac{i}{2}\;
\hat{e}^a_I\;(\tilde{\psi}^\dagger\tilde{\sigma}^I\;\nabla^{H(L)}_a\tilde{\psi}
-c.c.)+\hat{V}
\ea
known as spatial diffeomorphism and Hamiltonian constraints 
respectively with mass term $\hat{V}$ and the hybrid connection 
\be \label{3.61a}
\hat{\nabla}_a \hat{\psi}
:=\partial_a \tilde{\psi}+\Gamma^{H(L)}_a\hat\tilde{\psi},\;\;
\Gamma_c^{H(L)}=
(-\epsilon^{0lJK}/2+i\eta^{0[J}\eta^{K]l})\;\tau_l\; [\Gamma^H]_{cJK},\;
\ee
respectively as defined above. It follows that $P^t_I$ is stable when 
$P^t_I=G_{IJ}=C_a=C=0$.\\
\\
\\
{\bf Stability of primary constraint $G_{IJ}$}\\ 
\\
As the $G_{IJ}$ form a closed algebra isomorphic to the Lorentz algebra
we have 
\be \label{3.69b}
\{G_{IJ},G_{KL}\}=4\; \eta_{[K[J} G_{I]L]}
\ee
Since
\be \label{3.69}
\vec{C}(\vec{N})=
\int\; d^3x\; (P^\mu_I \;[{\cal L}_{\vec{N}} e^I]_\mu+i\hat{\psi}^\dagger\;
[{\cal L}_{\vec{N}} \hat{\psi}])
\ee
we have  
\be \label{3.70}
\{\vec{C}(\vec{N}),e_\mu^I\}=[{\cal L}_{\vec{N}} e^I]_\mu,\;\;
\{\vec{C}(\vec{N}),\tilde{\psi}\}=[{\cal L}_{\vec{N}} \tilde{\psi}]
\ee
therefore it generates spatial diffeomorphisms. In particular 
$\{\vec{C}(\vec{N}),m_I\}=N^a m_{I,a}$ since $m_I$ is a spatial scalar
and 
$\{\vec{C}(\vec{N}),G_{IJ}\}=(N^a G_{IJ})_{,a}$ because $G_{IJ}$ is a 
spatial scalar density of weight one. Finally, $C$ is manifestly Lorentz 
invariant, hence
\be \label{3.70a}
\{C(N),G_{IJ}\}=0
\ee
It follows that $G_{IJ}$ does not imply additional secondary constraints
and is already stable when $P^t_I=G_{IJ}=C_a=C=0$.\\
\\
\\
{\bf Stability of secondary constraint $C_a$}\\ 
\\
The stability of $C_a$ then follows from a standard argument:
Since $C_a$ manifestly generates spatial diffeormorphisms 
with $(e_t^I,P^t_I)$ a scalar and scalar density respectively,
$(e_a^I,P^a_I)$ a co-vector and vector density respectively,
$(\hat{\psi}_A,\hat{\psi}_A^\ast)$ scalar half-densities 
respectively, it follows that $C_a$ is a co-vector density and 
$C$ a scalar density. Thus without further computation 
\be \label{3.70b}
\{\vec{C}(\vec{N}),C_a\}=[{\cal L}_{\vec{N}} C]_a,\;
\{\vec{C}(\vec{N}),C\}=[{\cal L}_{\vec{N}} C]
\ee
It follows that $C_a$ is stable when $P^t_I=G_{IJ}=C_a=C=0$.\\
\\
\\
{\bf Stability of secondary constraint $C$}\\
\\
\\
From the above we have $\{P^t_I,C\}=\{G_{IJ},C\}=0,\; \{C_a,C\}\propto 
C$. Thus, the only computation left to do is the Poisson bracket 
$\{C(M),C(N)\}$ with $C(M)=\int\; d^3x\; M(x) \; C(x)$ and similar 
for $C(N)$. To organise this non-trivial computation we split 
\be \label{3.70c}
C=C^G+C^F,\;\; C^G=T+K,\;\;
C^F=C^F_D+C^F_{ND},\;\;C^F_D=C^F_{FD}+C^F_{GD}
\ee
with the following meanings: $C^G$ is the purely gravitational piece which 
can be further split into the kinetic term $T$ depending quadratically
on the $P^a_I$ while $K$ is linear in the Ricci scalar $R[q]$. The fermionic 
piece $C^F$ is split into a piece $C^F_D$ which depends linearly on one 
spatial derivative of either $\psi,\psi^\ast$ or of $e_a^I$ and a piece 
$C_{ND}$ containing no spatial derivatives and is identical to the mass term
$\hat{V}$. Finally $C^F_D$ is further split into $C^F_{GD}$ which is linear 
in the hybrid connection while $C^F_{FD}$ is linear in fermionic derivatives.

A helpful identity is 
\be \label{3.70d}
\{C(M),C(N)\}=\frac{1}{2}\int\; d^3x\; d^3y\;[M(x)\; N(y)-M(y)\;N(y)]\;\
\{C(x),C(y)\}
\ee
which shows that contributions to $\{C(x),C(y)\}$ proportional to the 
$\delta(x,y)$ distribution (so-called ultra-local terms)
are deleted from the computation. We call this principle ultra-locality.
Then
\ba \label{3.70e}
&&\{C(M),C(N)\} 
=
\{C^G(M),C^G(N)\}+\{C^G(M),C^F(N)\}-\{C^G(N),C^F(M)\}
+\{C^F(M),C^F(N)\}     
\nonumber\\
&=&
\{C^G(M),C^G(N)\}+\{T(M),C^F(N)\}-\{T(N),C^F(M)\}
+\{C^F_D(M),C^F_D(N)\}     
\nonumber\\
&& +\{C^F_D(M),C^F_{ND}(N)\}     
-\{C^F_D(N),C^F_{ND}(N)\}     
\\
&=&
\{C^G(M),C^G(N)\}+\{T(M),C^F_{GD}(N)\}-\{T(N),C^F_{GD}(M)\}
+\{C^F_{FD}(M),C^F_{FD}(N)\}     
\nonumber\\
&& 
+\{C^F_{FD}(M),C^F_{GD}(N)\}     
-\{C^F_{FD}(N),C^F_{GD}(M)\}     
+\{C^F_{FD}(M),C^F_{ND}(N)\}     
-\{C^F_{FD}(N),C^F_{ND}(N)\}     
\nonumber
\ea
where we have used in the second step that
$K$ has vanishing Poisson brackets 
with all parts of $C^F$ and ultra-locality of $\{C^F_{ND}(x),C^F_{ND}(y)\}$,
in the third we have used 
ultra-locality of $\{C^F_{GD}(x),C^F_{GD}(y)\}$ and of 
$\{C^F_{GD}(x),C^F_{ND}(y)\}$.  

We begin with the contributions of the form $\{C^F_{FD}(x),C^F_{ND}(y)\}$
which contain the mass terms. It will be sufficient to consider one species 
of left and right chiral fermions each, all other cases can be easily adapted 
to this case. Then 
\ba \label{3.70f}
\hat{V} &=&\frac{i}{2}\{
M_D\; [\hat{\chi}^\dagger \hat{\psi}-\hat{\psi}^\dagger \hat{\psi}]  
+i\tilde{M}_D[\hat{\chi}^\dagger \hat{\psi}+\hat{\psi}^\dagger \hat{\chi}]  
\nonumber\\
&&
+M_M^L\; [\hat{\psi}^T\epsilon \hat{\psi}+\hat{\psi}^\dagger\epsilon 
\hat{\psi}^\ast]  
+i\tilde{M}_M^L\; [\hat{\psi}^T\epsilon \hat{\psi}-\hat{\psi}^\dagger\epsilon 
\hat{\psi}^\ast]  
\nonumber\\
&&
+M_M^R\; [\hat{\chi}^T\epsilon \hat{\chi}+\hat{\chi}^\dagger\epsilon 
\hat{\chi}^\ast]  
+i\tilde{M}_M^R\; [\hat{\chi}^T\epsilon \hat{\chi}-\hat{\chi}^\dagger\epsilon 
\hat{\chi}^\ast]  
\}
\nonumber\\
& =:& 
\frac{i}{2}
\{
z_D (\hat{\chi}^\dagger\hat{\psi}) 
+z_M^L (\hat{\chi}^T\epsilon\hat{\psi}) 
+z_M^R (\hat{\chi}^T\epsilon\hat{\chi})-c.c. 
\}
\ea
where the subscripts $D,M$ stand for Dirac and Majorana respectively and we 
have introduced the complex masses 
$z_D=M_D+i\tilde{M}_D,\;z_D^{L/R}=M_M^{L/R}+i\tilde{M}_M^{L/R}$. On the 
other hand 
\be \label{3.70g}
C^F_{FD}=-\frac{i}{2} \hat{e}^a_I\; [
\tilde{\psi}^\dagger\tilde{\sigma}^I\tilde{\psi}_{,a}
-\tilde{\chi}^\dagger\underset{\sim}{\sigma}^I\tilde{\chi}_{,a}-c.c.]
\ee
Thus we need the brackets (remember 
$h\tilde{\psi}=\hat{\psi},\;h^{-1}\tilde{\chi}=\hat{\chi}$ and $h=h^\dagger$)
\ba \label{3.70h}
[\tilde{\psi}_A(x),\hat{\psi}^\ast_B(y)]_+=
h^{-1}_{AB}(x) \;\delta(x,y),\;\; 
[\hat{\psi}_A(x),\tilde{\psi}^\ast_B(y)]_+=
h^{-1}_{AB}(y) \;\delta(x,y),\;\; 
[\tilde{\chi}_A(x),\hat{\chi}^\ast_B(y)]_+=
\nonumber\\
h_{AB}(x) \;\delta(x,y),\;\; 
[\hat{\chi}_A(x),\tilde{\chi}^\ast_B(y)]_+=
h_{AB}(y) \;\delta(x,y),\;\; 
\ea
It follows with the notation $\omega_{xy}=M(x)N(y)-M(y)N(x)$
\ba \label{3.70i}
&& \{C^F_{FD}(M),C^F_{ND}(N)\}-\{C^F_{FD}(N),C^F_{ND}(M)\}
=-i\;([C^F_{FD}(M),C^F_{ND}(N)]-[C^F_{FD}(N),C^F_{ND}(M)])
\nonumber\\
&=&\frac{i}{4}\int\; d^3x\;d^3y\; \omega_{xy}\;\hat{e}^a_I(x)
\{
\nonumber\\
&&
\tilde{\sigma}^I_{AB}\; \delta_{CD}\;
[(\tilde{\psi}^\ast_A\tilde{\psi}_B-c.c)(x),
(z_D \hat{\chi}_C^\ast \hat{\psi}_D-c.c.)(y)] 
\nonumber\\
&&
-\underset{\sim}{\sigma}^I_{AB}\; \delta_{CD}\;
[(\tilde{\chi}^\ast_A\tilde{\chi}_B-c.c)(x),
(z_D \hat{\chi}_C^\ast \hat{\psi}_D-c.c.)(y)] 
\nonumber\\
&&
\tilde{\sigma}^I_{AB}\; \epsilon_{CD}\;
[(\tilde{\psi}^\ast_A\tilde{\psi}_B-c.c)(x),
(z_M^L \hat{\psi}_C \hat{\psi}_D-c.c.)(y)] 
\nonumber\\
&&
-\underset{\sim}{\sigma}^I_{AB}\; \epsilon_{CD}\;
[(\tilde{\chi}^\ast_A\tilde{\chi}_B-c.c)(x),
(z_M^R \hat{\chi}_C \hat{\chi}_D-c.c.)(y)] 
\}
\ea
Using again $[AB,C]=A\;[B,C]_+ - [A,C]_+\; B$ and noting e.g. 
$[\tilde{\psi}_A^\ast(x),\hat{\psi}_D(y)]_+=h^{-1}_{DA}(x)\delta(x,y)$
etc., using integration by parts where the derivative must hit $\omega_{x,y}$
one finds after considerable algebraic manipulations and with 
the abbreviation $\omega_a=M\;N_{,a}- M_{,a} N$
\ba \label{3.70j}
&& \{C^F_{FD}(M),C^F_{ND}(N)\}-\{C^F_{FD}(N),C^F_{ND}(M)\}
=
\frac{i}{4}\int\; d^3x\; \omega_a\;\hat{e}^a_I\;
\{
\nonumber\\
&& z_D [\hat{\chi}^\dagger\; h^{-1}\;\tilde{\sigma}^I\; h^{-1}\;\hat{\psi} 
-\hat{\chi}^\dagger\; h\;\underset{\sim}{\sigma}^I\; h\;\hat{\psi}]
\nonumber\\ 
&& -2\;z_M^L\; \hat{\psi}^T\epsilon\; h^{-1}\; \tilde{\sigma}^I\; h^{-1}\;
\hat{\psi}
+2\;z_M^R\; \hat{\chi}^T\epsilon\; h\; \underset{\sim}{\sigma}^I\; h\;\hat{\chi}
\nonumber\\
&& -c.c. \}
\ea
Since (\ref{3.70j}) is the only contribution to the $\{C,C\}$ bracket that 
contains the mass terms, for that bracket to close (\ref{3.70j}) among 
the already determined constraints, it would need 
to be a term appearing in $C$ again because the mass terms only appear in 
$C$. In other words, (\ref{3.70j}) would need to be proportional to $\hat{V}$.
This is certainly not the case. We recall that 
$\underset{\sim}{\sigma}^0=-\tilde{\sigma}^0=-1_2$ and 
$\underset{\sim}{\sigma}^j=\tilde{\sigma}^j=\sigma_j$ so that 
the Dirac term is proportional to 
\be \label{3.70k}
\hat{e}^a_0\;  
\hat{\chi}^\dagger\; [h^{-2}\;+ h^2]\;\hat{\psi}]
+\hat{e}^a_j\;  
\hat{\chi}^\dagger\; [h^{-1}\;\sigma_j h^{-1}-h\;\sigma_j\; h]\;\hat{\psi}]
\ee
which vanishes iff $m_j=0$ as $h=1_2$ at $m_j=0$ and 
since $\hat{e}^a_0=-q^{ab} e_b^0$ vanishes iff $m_j=0$. On the other hand for 
the Majorana terms we note the identity 
\be \label{3.70l}
\hat{\psi}^T\;M\; \hat{\psi}=\frac{1}{2}{\rm Tr}(M\epsilon^{-1})\;
\hat{\psi}^T\;\epsilon\; \hat{\psi}
\ee
for any matrix $M$ which for the matrices appearing in (\ref{3.70j}) yields
\be \label{3.70m}
\hat{e}^a_I
{\rm Tr}(\epsilon\; h^{-1}\; \tilde{\sigma}^I\; h^{-1}\epsilon^{-1})
=\hat{e}^a_I {\rm Tr}(\tilde{\sigma}^I\; h^{-2})=-2 \hat{e}^a_I\;m^I=0,\;\;
\hat{e}^a_I\;{\rm Tr}(\epsilon\; h\; \underset{\sim}{\sigma}^I\; h\epsilon^{-1})
=\hat{e}^a_I\; {\rm Tr}(\underset{\sim}{\sigma}^I\; h^2)=2\hat{e}^a_I\;m^I=0
\ee
Thus as soon as $z_D$  
is not vanishing, the $\{C,C\}$ does not close among the already 
determined constraints. As Dirac mass terms (or Yukawa terms) are 
experimentally 
verified the only possibility is that (\ref{3.70j}) must be proportional to 
a further secondary constraint. That further secondary constraint is 
obviously the time gauge constraint
\be \label{3.70n}
T^j:=m^j=0
\ee
Thus when there are Dirac mass or Yukawa interaction terms present in the 
Lagrangian as it is the case in the standard model, the $\{C,C\}$ can only 
close up to the constraints $P^t_I, G_{IJ}, C_a, C$ {\it and} $T^j$. 
This enables us to simplify the calculation of the remaining brackets 
as follows:\\
We introduce the co-triad $\tilde{e}_a^j$ which coincides with the field 
$e_a^I$ for $I=j$, i.e. $\tilde{e}_a^j=e_a^j$. From it we construct the 
3-metric $\tilde{q}_{ab}=\delta_{jk}\; \tilde{e}_a^j\; \tilde{e}_b^k$, from 
this its Levi-Civita connection $\tilde{\Gamma}^a_{bc}$ and the 
spin connection of the triad defined by 
\be \label{3.70o}
\partial_a \tilde{e}_b^j-\tilde{\Gamma}^c_{ab}\; \tilde{e}_c^j+
\tilde{\Gamma}_a\;^{jk}\; \tilde{e}_{bk}=0
\ee
We have explicitly 
\be \label{3.70p}
m_j=-\sqrt{\frac{\det(\tilde{q})}{\det(q)}}\; e_a^0\; \tilde{e}^a_j
\ee
where $\tilde{e}^a_j \tilde{e}_b^j=\delta^a_b$ defines the correponding 
triad. It follows $e_a^0=-T^j \tilde{e}_a^j$ plus terms of higher order 
in $T^j$. Note also that $\tilde{e}^a_j=\tilde{q}^{ab} \tilde{e}_b^j$.
Correspondingly we can now expand all terms in $C$ in powers of 
$T^j$ and denote the term of zeroth order by $\tilde{C}$. This means that 
in $\tilde{C}$ as compared to $C$ we replace 1. $q_{ab}$ by $\tilde{q}_{ab}$,
2. the momentum combination $P^{ab}=\frac{1}{2} 
P^{(a}_I \hat{e}^{b)I}$ by $P^{(a}_j \tilde{e}^{b)j}$, the Ricci sclar
$R[q]$ by $R[\tilde{q}]$, 3. $\tilde{\psi},\tilde{\chi}$ by 
$\hat{\psi},\hat{\chi}$ and 4. the hybrid connection $[\Gamma^H_a]^{IJ}$ 
of $e_a^I$ by the spin connection $\tilde{\Gamma}_a\;^{jk}$ of 
$\tilde{e}_a^j$. Only the last replacement is not immediately obvious:
By the explicit formula for the relevant term involving the hybrid 
connection in $C$ we have 
\be \label{3.70q}
[\Gamma^H]_{IJK}:=\hat{e}^a_I\; [\Gamma^H_a]_{JK}=
\hat{e}^a_{[I} \hat{e}^b_{J]}+m_{[I} \hat{e}^a_{J]}\; m_{K,a}
-(J \leftrightarrow K) +(I \leftrightarrow K)
\ee
Obviously $m_{k,a}$ and $m_{0,a}=m^j m_{j,a}/m_0$ are at least 
of linear order in $T_j$
and since $\hat{e}^a_I=q^{ab} e_{bI}$ we see that any component of 
$[\Gamma^H]_{IJK}$ for which either of $I,J,K$ takes the value zero is 
linear in $e_a^0\propto m_j \tilde{e}_a^j$ and thus in $m_j$. It follows altogether that 
$\tilde{\psi}^\dagger \nabla_a^{H(L)} \tilde{\psi}-c.c.$ is replaced by
$\hat{\psi}^\dagger \tilde{\nabla}_a^{(L)} \hat{\psi}-c.c.$ where 
\be \label{3.70r}
\tilde{\Gamma}^{(L)}_a=\tau_l(-\epsilon^{0ljk}/2+i\eta^{0[j}\eta^{k]l})
\tilde{\Gamma}_a\;^{jk}=\tau_l \tilde{\Gamma}_a^l=
\tilde{\Gamma}^{(R)}_a
\ee
Thus we have $C=\tilde{C}+\Delta$ where the correction term $\Delta$ contains 
powers of $T^j$ of at least first order. Then 
\be \label{3.70s}
\{C(M),C(N)\}
=
\{\tilde{C}(M),\tilde{C}(N)\}
+\{\tilde{C}(M),\Delta(N)\}
-\{\tilde{C}(N),\Delta(M)\}
+\{\Delta(N),\Delta(M)\}
\ee
If we set $\Delta=\Delta_j T^j$ we see that the fourth term in (\ref{3.70s}) 
is at least linear in $T^j$ because $\{T^j,T^k\}=0$ and for the second and 
third term we have
$\{\tilde{C}(M),\Delta(N)\}=\{\tilde{T}(M),\Delta(N)\}$ modulo terms linear
in $T^j$ because only $\tilde{P}^{ab}$ contained in $\tilde{T}$ (the analog 
of the kinetic term $T$ of $C$ in $\tilde{C}$) do not Poisson commute with 
$T^j$. However 
\be \label{3.70t}
\{\tilde{P}^{ab},T^j\}=
\frac{1}{2} \tilde{e}^{(ak}\;\{P^{b)}_k, e_c^0\} \; \tilde{e}^{cj}
\;\sqrt{\frac{\det(\tilde{q})}{\det(q)}}
=0
\ee
It follows that 
$\{C(M),C(N)\}=\{\tilde{C}(M),\tilde{C}(N)\}$ modulo terms at least 
linear in $T^j$. 

The strategy will therefore be to show that the $\tilde{C}$ brackets 
close among $P^t_I, G_{IJ}, C_a, C, T^j$. We then  would have established 
that the $C$ brackets also close among those constraints so that except 
for $T^j$ no additional secondary constraints are induced by the stability 
requirement on $C$. We denote by 
$\tilde{C}^G,
\tilde{T},\tilde{K},\tilde{C}^F_{FD},\tilde{C}^F_{GD},\tilde{C}^F_{ND}$ 
the analogs of 
$C^G,T,K,C^F_{FD},C^F_{GD},C^F_{ND}$ with the replacements spelled out above.
Then the same calculation as in (\ref{3.70e} reveals that 
\ba \label{3.70u}
&& \{\tilde{C}(M),\tilde{C}(N)\}=
\{\tilde{C}^G(M),\tilde{C}^G(N)\}
+[\{\tilde{T}(M),\tilde{C}^F_{GD}(N)\}-\{\tilde{T}(N),\tilde{C}^F_{GD}(M)\}]
+\{\tilde{C}^F_{FD}(M),\tilde{C}^F_{FD}(N)\} 
\nonumber\\    
&& +[\{\tilde{C}^F_{FD}(M),\tilde{C}^F_{GD}(N)\}     
-\{\tilde{C}^F_{FD}(N),\tilde{C}^F_{GD}(M)\}]     
+[\{\tilde{C}^F_{FD}(M),\tilde{C}^F_{ND}(N)\}     
-\{\tilde{C}^F_{FD}(N),\tilde{C}^F_{ND}(N)\}]     
\ea
The last square bracket term vanishes exactly because it equals 
(\ref{3.70j}) evaluated at $m_j=0$.  
We continue with the piece $\{\tilde{C}^G(M),\tilde{C}^G(N)\}$ 
and note the identities
\ba \label{3.76}
&& \{\tilde{P}^{ab}(x),\tilde{q}_{cd}(y)\}
=\frac{1}{2}\;2\; \tilde{e}^{(aj}(x)\;\{P^{b)}_j(y),e^k_{(d}(y)\} e_{c)k}(y)
=\delta^a_{(c} \delta^b_{d)} \delta(x,y)
\nonumber\\
&& \{\tilde{P}^{ab}(x),\tilde{P}^{cd}(y)\}
=\frac{1}{4}[ 
\tilde{e}^{(aj}(x)\;\{P^{b)}_j(y),\tilde{e}^{(c}_k(y)\} P^{d)k}(y)
-\tilde{e}^{(ck}(y)\;\{P^{d)}_k(y),\tilde{e}^{(a}_j(x)\} P^{b)j}(x)]
\nonumber\\
&=&
-\frac{1}{4}\;[ 
\tilde{e}^{(aj}(x)\;\{P^{b)}_j(y),e_f^l(y)\}\; \tilde{e}^f_k(y)\; 
\tilde{e}^{(c}_l(y)\;P^{d)k}(y)
-\tilde{e}^{(ck}(y)\;\{P^{d)}_k(y), \tilde{e}_f^l(x)\}\;
\tilde{e}^f_j(x)\; \tilde{e}^{(a}_l(x)\;P^{b)j}(x)]
\nonumber\\
&=&
-\frac{1}{4}\;\delta(x,y)\;[ 
\tilde{e}^{(aj}(x)\;\tilde{e}^{b)}_k(y)\; \tilde{e}^{(c}_j(y)\;P^{d)k}(y)
-\tilde{e}^{(ck}(y)\;\tilde{e}^{d)}_j(x)\; \tilde{e}^{(a}_k(x)\;P^{b)j}(x)]
\nonumber\\
&=&
-\frac{1}{4}\;\delta(x,y)\;[
\tilde{e}^{(a}_j\;\tilde{q}^{b)(c}\;P^{d)j}
-\tilde{e}^{(c}_j\;\tilde{q}^{d)(a}\;P^{b)j}]
\nonumber\\
&=&
-\frac{1}{4}\;\delta(x,y)\;[
\tilde{e}^{(a}_j\;\tilde{q}^{b)(c}\;P^{d)j}
-\tilde{e}^{(d}_j\;\tilde{q}^{c)(b}\;P^{a)j}]
\nonumber\\
&=&-\epsilon^{adf} \epsilon_{fgh}
\frac{1}{4}\;\delta(x,y)\;
\tilde{e}^{(f}_j\;\tilde{q}^{b)(c}\;P^{g)j}]
\ea
In contrast to the vacuum case where this expression is proportional to a 
rotation constraint, in the case with fermions this term is not proportional
to a constraint, however, it is ultra-local, i.e. proportional to a 
$\delta$ distribution. We therefore can treat the 
$\tilde{P}^{ab}$ as mutually Poisson commuting in the 
$\{\tilde{T}(M),\tilde{T}(N)\}$ term just as in the vacuum case 
which therefore vanishes and thus can 
copy the the well known result
\be \label{3.78}  
\{\tilde{C}^G(M),\tilde{C}^G(N)\}=-\int\; d^3x\; 
\tilde{P}^{ab}\;[{\cal L}_{\vec{L}} \tilde{q}]_{ab},\;\;
L^a=\tilde{q}^{ab}\omega_b, \;\omega_b=
M\;N_{,b}-M_{,b}\;N
\ee
Note that the integrand is {\it not} $P^a_j [{\cal L}_{\vec{L}} \tilde{e}]_a^j$ 
because the gravitational part just depends on the combination 
$\tilde{P}^{ab}$ 
and not the full $P^a_j$. 

To write it in the desired form we 
use the identity
\ba \label{3.78a}
&& \tilde{P}^{ab} [{\cal L}_{\vec{L}} \tilde{q}]_{ab}
=P^{(a}_j\; \tilde{e}^{b)j} [{\cal L}_{\vec{L}} \tilde{e}^k]_a \; \tilde{e}^k_b
=[P^a_j\; \tilde{e}^{bj} -P^{[a}_j\; \tilde{e}^{b]j}]\; 
[{\cal L}_{\vec{L}} \tilde{e}^k]_a \; \tilde{e}^k_b
\nonumber\\
&=&
P^a_j \;[{\cal L}_{\vec{L}} \tilde{e}^k]_a 
+\frac{1}{2\; \tilde{e}}\epsilon^{abc}
\tilde{e}_c^j\; \tilde{R}^G_j\; \tilde{e}_b^k\; 
[{\cal L}_{\vec{L}} \tilde{e}^k]_a
\nonumber\\
&=& P^a_j \;[{\cal L}_{\vec{L}} \tilde{e}^k]_a 
+\frac{1}{2}\epsilon^{kjl} \tilde{e}^a_l \;\tilde{R}^G_j\; 
[{\cal L}_{\vec{L}} \tilde{e}^k]_a
\ea
with $\tilde{e}=\det(\{\tilde{e}_a^j\}),\; \tilde{R}^G_j=\epsilon_{kjl} 
\tilde{e}_a^k P^{al}$.
Note that $R_j=R^G_j+R^F_j,\; R^G_j=-\epsilon_{jkl} e_{\mu k} P^\mu_l
=\tilde{R}^G_j-\epsilon_{jkl} e_t^k P^t_l$, $R^F_j=\frac{1}{2}\;\hat{F}_j,\; 
\hat{F}_j=\hat{\psi}^\dagger\sigma_j\hat{\psi}$ is the full rotation 
constraint. Thus $\tilde{R}_j=\tilde{R}^G_j+R^F_j=R_j+\epsilon_{jkl} 
e_t^k P^t_l$ is a linear combination of rotation constraint and the $P^t_l$
constraints. 
 
Next we write out explicitly
\be \label{3.78c}
\tilde{C}^F_{FD}=\frac{i}{2} \tilde{e}^a_j[
\hat{\psi}^\dagger \sigma_j \hat{\psi}_{,a}-
\hat{\psi}_{,a}^\dagger \sigma_j \psi],\;\;
\tilde{C}^F_{GD}=\frac{1}{2} \; (\tilde{e}^a_j 
\tilde{\Gamma}_a^j)\; \hat{\psi}^\dagger\hat{\psi}
\ee
Form now on and until further notice, we drop the hat in $\hat{\psi}$  and 
the tilde in $\tilde{e}_a^j, \tilde{e}^a_j,\tilde{\Gamma}_a^j$  
for notational simplicity. We start with the brackets containing the 
fermionic derivatives and 
use the same techniques as in (\ref{3.68}), abbreviating derivatives 
of the delta-distribution by $\delta_{,x^a}=\partial\delta(x,y)/\partial x^a$
etc., integrating by parts to remove them and collecting terms with no, one 
and two derivatives of $M$ or $N$ 
\ba \label{3.80}
&& \{\tilde{C}^F_{FD}(M),\tilde{C}^F_{FD}(N)\}
= -\frac{1}{4}\;\int\; d^3x\;\int\;d^3y\;e^a_j(x)\;
e^b_k(y)\;M(x)\;N(y)\;
\nonumber\\
&&
\{[\psi^\dagger\;\sigma_j\psi_{,a}-\psi_{,a}^\dagger\;\sigma_j\psi](x),
[\psi^\dagger\;\sigma_k\psi_{,b}-\psi_{,b}^\dagger\;\sigma_b\psi](y)\}
\nonumber\\
&=& i\frac{1}{4}\;\int\; d^3x\;\int\;d^3y\;e^a_j(x)\;
e^b_k(y)\;M(x)\;N(y)\;
\nonumber\\
&&
\{
\delta_{,x^a}\; \psi^\dagger(x)\sigma_j\sigma_k\psi_{,b}(y)
-\delta_{,y^b}\; \psi^\dagger(y)\sigma_k\sigma_j\psi_{,a}(x)
-\delta_{,x^a y^b}\; \psi^\dagger(x)\sigma_j\sigma_k\psi(y)
\nonumber\\
&&
+\delta_{,x^a y^b}\; \psi^\dagger(y)\sigma_k\sigma_j\psi(x)
+\delta_{,y^b}\; \psi^\dagger_{,a}(x)\sigma_j\sigma_k\psi(y)
-\delta_{,x^a}\; \psi^\dagger_{,b}(y)\sigma_k\sigma_j\psi(x)
\}
\nonumber\\
&=& 
i\frac{1}{4}\;\int\; d^3x\; 
\nonumber\\
&&
\{
- [M e^a_j\psi]_{,a}^\dagger\sigma_j\sigma_k [N e^b_k \psi_{,b}]
+[N e^b_k \psi]_{,b}^\dagger\sigma_k\sigma_j[M e^a_j \psi_{,a}]
-[M e^a_j\psi]_{,a}^\dagger\sigma_j\sigma_k [N e^b_k \psi]_{,b}]
\nonumber\\
&&
+[N e^b_k \psi]_{,b}^\dagger\sigma_k\sigma_j[M e^a_j\psi]_{,a}
-[M e^a_j \psi_{,a}]^\dagger\sigma_j\sigma_k [N e^b_k \psi]_{,b}
+[N e^b_k \psi_{,b}]^\dagger\sigma_k\sigma_j [M e^a_j \psi]_{,a}
\}
\nonumber\\
&=& 
i\frac{1}{4}\;\int\; d^3x\; 
\{
\omega_a\;[
2 e^a_j e^b_k (\psi^\dagger\sigma_j\sigma_k\psi_{,b}
-\psi{,b}^\dagger\sigma_k\sigma_j\psi)+e^a_j e^b_{k,b}
\psi^\dagger[\sigma_jm\sigma_k]\psi]
-M_{,a} N_{,b} e^a_j e^b_k \psi^\dagger[\sigma_j \sigma_k]\psi
\}
\nonumber\\
&=& 
i\frac{1}{4}\;\int\; d^3x\; 
\{
\omega_a\;[
2q^{ab}(\psi^\dagger\psi_{,b}-\psi_{,b}^\dagger\psi)
+2i e^a_j e^b_k \epsilon_{jkl} (\psi^\dagger\sigma_l\psi)_{,b}
+2i \epsilon_{jkl} e^a_j e^b_{k,b} (\psi^\dagger\sigma_l\psi)]
-2i M_{,a} N_{,b} e^a_j e^b_k \epsilon_{jkl} 
(\psi^\dagger\sigma_l \psi)
\}
\nonumber\\
&=& 
i\frac{1}{2}\;\int\; d^3x\; 
\{
\omega_a\;
q^{ab}(\psi^\dagger\psi_{,b}-\psi_{,b}^\dagger\psi)
+i\epsilon_{jkl}(\psi^\dagger\sigma_l\psi)
[-(e^a_j e^b_k \omega_a)_{,b}  
+e^a_j e^b_{k,b} \omega_a 
- M_{,a} N_{,b} e^a_j e^b_k]
\}
\ea
Next, again dropping ultra-local terms
\ba \label{3.81}
&&\{\tilde{C}^F_{FD}(M),\tilde{C}^F_{GD}(N)\}
-\{\tilde{C}^F_{FD}(N),\tilde{C}^F_{GD}(M)\}
=-i\;
([\tilde{C}^F_{FD}(M),\tilde{C}^F_{GD}(N)]
-[\tilde{C}^F_{FD}(N),\tilde{C}^F_{GD}(M)])
\nonumber\\
&=& \int\;d^3\; d^3y\; [M(x)\;N(y)-M(y)\; N(x)]\;
[\tilde{C}^F_{FD}(x),\tilde{C}^F_{GD}(y)]
\nonumber\\
&=& \frac{1}{4}  
\int\;d^3\; d^3y\; [M(x)\;N(y)-M(y)\; N(x)]\;
e^a_j(x)\; e^b_k(y)\;\Gamma_b^k(y)\;[\sigma_j]_{AB} \delta_{CD}\;
\times
\nonumber\\
&& 
\{\psi^\ast_A(x)\;[\psi_{B,a}(x),\psi^\ast_C(y)\psi_D(y)]
-[\psi^\ast_{A,a}(x),\psi^\ast_C(y)\psi_D(y)]\;\psi_B(x)\}
\nonumber\\
&=& \frac{1}{4}  
\int\;d^3\; d^3y\; [M(x)\;N(y)-M(y)\; N(x)]\;
e^a_j(x)\; e^b_k(y)\;\Gamma_b^k(y)\; [\sigma_j]_{AB} \delta_{CD}\;
\delta_{,x^a}\times
\nonumber\\
&&
\{\delta_{BC} \psi^\ast_A(x)\;\psi_D(y)+\delta_{AD}\psi^\ast_C(y)\;\psi_B(x)\}
\nonumber\\
&=& -\frac{1}{2}  
\int\;d^3\; [M_{,a}\;N-M\; N_,a]\;
e^a_j\; e^b_k\;\Gamma_b^k\; (\psi^\dagger \sigma_j\psi)
\nonumber\\
&=& 
\frac{1}{2}  
\int\;d^3\; \omega_a\;
e^a_j\; e^b_k\;\Gamma_b^k\; (\psi^\dagger \sigma_j\psi)
\ea
Finally also dropping the tilde in $\tilde{q}_{ab}$ for simplicity
\ba \label{3.82}
&&\{\tilde{T}(M),\tilde{C}^F_{GD}(N)\}-\{T(N),\tilde{C}^F_{GD}F(M)\}
=\int\;d^3x\;\int\; d^3y\;[M(x) N(y)-M(y) N(x)]\;
\times
\nonumber\\
&&
\{(\frac{\tilde{P}_ab \tilde{P}^{ab}-\tilde{P}^2/2}{\sqrt{\det(q)}}(x),
\frac{1}{2} 
(e_c^j\Gamma_c^j \psi^\dagger\psi)(y)\}
\nonumber\\
&=& -\frac{1}{2}\;\int\;d^3x\;\int\; d^3y\;[M(x) N(y)-M(y) N(x)]\;
\times
\nonumber\\
&&
[\det(q)]^{-1/2}(x)\;
([\tilde{P}_{ab}-\tilde{P} q_{ab}/2]\;e^b_m)(x)\;
(\psi^\dagger\psi)(y)\;
\{P^a_m(x),(e_c^j\Gamma_c^j)(y) \}
\nonumber\\
&=& -\frac{1}{2}\epsilon^{jkl}
\;\int\;d^3x\;\int\; d^3y\;[M(x) N(y)-M(y) N(x)]\;
[\det(q)]^{-1/2}(x)\;
([\tilde{P}_{ab}-\tilde{P} q_{ab}/2]\;e^b_m)(x)\;
(\psi^\dagger\psi)(y)\;
\times
\nonumber\\
&&
\{P^a_m(x),
(e^c_j e^d_k e_{[dl,c]}
-e^c_j e^d_l e_{[dk,c]}
-e^c_k e^d_l e_{[dj,c]})(y) \}
\nonumber\\
&=& -\frac{1}{2}\epsilon^{jkl}
\;\int\;d^3x\;\int\; d^3y\;[M(x) N(y)-M(y) N(x)]\;
[\det(q)]^{-1/2}(x)\;
([\tilde{P}_{ab}-\tilde{P} q_{ab}/2]\;e^b_m)(x)\;
(\psi^\dagger\psi)(y)\;
\times
\nonumber\\
&&
\delta_{,y^{[c}} \delta_{d]}^a\;
(e^c_j e^d_k \delta_{ml}
-e^c_j e^d_l \delta_{mk}
-e^c_k e^d_l \delta_{mj})(y)
\nonumber\\
&=& \frac{1}{2}\epsilon^{jkl}
\;\int\;d^3x\;\omega_{[c}\; [\tilde{P}_{d]b}-\tilde{P} 
q_{d]b}/2]\;(\psi^\dagger\psi)\;
[\det(q)]^{-1/2}\;
(e^c_j e^d_k e^b_l -e^c_j e^d_l e^b_k -e^c_k e^d_l e^b_j)
\nonumber\\
&=& -\frac{1}{2}\epsilon^{jkl}
\;\int\;d^3x\;\omega_c\; [\tilde{P}_{db}-\tilde{P} q_{db}/2]\;
(\psi^\dagger\psi)\;
[\det(q)]^{-1/2}\;
(e^{[c}_j e^{d]}_k e^b_l -e^{[c}_j e^{d]}_l e^b_k -e^{[c}_k e^{d]}_l e^b_j)
\nonumber\\
&=& \frac{1}{2}
\epsilon^{cda}
\;\int\;d^3x\;\omega_c\; [\tilde{P}_{db}-\tilde{P} 
q_{db}/2]\;(\psi^\dagger\psi)\;
[\det(q)]^{-1}\;
(e_a^l e^b_l +e^a_k e^b_k -e_a^j e^b_j)
\nonumber\\
&=& \frac{1}{2}
\epsilon^{cda}
\;\int\;d^3x\;\omega_c\; [\tilde{P}_{da}-\tilde{P} q_{da}/2]\;
(\psi^\dagger\psi)\;
[\det(q)]^{-1}\;
\nonumber\\
&=& 0
\ea
Collecting all terms, setting $L^a=\tilde{q}^{ab} \omega_b,\; F_j=
\hat{\psi}^\dagger\sigma_j \hat{\psi}$ and 
\be \label{3.83a}
\int d^3\; N^a \tilde{C}_a=\int\; d^3x\; 
(P^a_j\;[{\cal L}_{\vec{N}} e^j]_a-\frac{i}{2}
[\hat{\psi}^\dagger {\cal L}_{\vec{N}}\hat{\psi}-c.c])=
\int d^3\; N^a [C_a-P^t_I e_{t,a}^I-P^a_0 {\cal L}_{\vec{N}} e_a^0 ]
\ee
which shows that $\tilde{C}_a$ is the same as $C_a$ modulo constraints 
$P^t_I,T^j\propto e_a^0$,
we find
\ba \label{3.83}
&& \{\tilde{C}(M),\tilde{C}(N)\} =\int\; d^3x\; 
\\
&&
\{
-P^a_j \;{\cal L}_{\vec{L}} e^k]_a 
-\frac{1}{2}\epsilon^{jkl}\; R^G_l\;e^a_j\; [{\cal L}_{\vec{L}} e^k]_a
\nonumber\\
&&
+\frac{i}{2}\;
(
\omega_a\;
q^{ab}(\psi^\dagger\psi_{,b}-\psi_{,b}^\dagger\psi)
+i\epsilon_{jkl}\; F_l\;
[-(e^a_j e^b_k \omega_a)_{,b}  
+e^a_j e^b_{k,b} \omega_a 
- M_{,a} N_{,b} e^a_j e^b_k]
)
\nonumber\\
&& +\frac{1}{2}\; \omega_a\;
e^a_j\; e^b_k\;\Gamma_b^k\; F_j
\}
\nonumber\\
&=& -\vec{C}(\vec{L}) +
\int\;d^3x\;
\{-
\frac{1}{2}\epsilon^{jkl}\; R^G_l\;e^a_j\; [{\cal L}_{\vec{L}} e^k]_a
-
\frac{1}{2}\;\epsilon_{jkl}\; F_l\;
[-(e^a_j e^b_k \omega_a)_{,b}  
+e^a_j e^b_{k,b} \omega_a 
- M_{,a} N_{,b} e^a_j e^b_k]
+
\frac{1}{2}\; \omega_a\;
e^a_j\; e^b_k\;\Gamma_b^k\; F_j
\}
\nonumber
\ea
We simplify 
\ba \label{3.84}
&&\epsilon^{jkl}\;[-(e^a_j e^b_k \omega_a)_{,b}  
+e^a_j e^b_{k,b} \omega_a 
- M_{,a} N_{,b} e^a_j e^b_k]
\nonumber\\
&=&
\epsilon^{jkl}\;[-e^a_{j,b} e^b_k \omega_a  
-e^a_j e^b_k \omega_{a,b}  
- M_{,a} N_{,b} e^a_j e^b_k]
\nonumber\\
&=&
\epsilon^{jkl}\;[-e^a_{j,b} e^b_k \omega_a  
- M_{,b} N_{,a} e^a_j e^b_k]
\nonumber\\
&=&
-\epsilon^{jkl}\;[e^a_{j,b} e^b_k \omega_a  
+\frac{1}{2} \omega_{a,b}\; e^a_j e^b_k]
\nonumber\\
&=&
-\epsilon^{jkl}\;[(\nabla_b e^a_j-\Gamma^a_{bc} e^c_j
-\Gamma_b\;^{jm} 
e^a_m) 
e^b_k \omega_a  
+\frac{1}{2} \omega_{a,b}\; e^a_j e^b_k]
\nonumber\\
&=&
-\epsilon^{jkl}\;[
-\Gamma_b\;^{jm} e^a_m\; e^b_k \omega_a  
+\frac{1}{2} \omega_{a,b}\; e^a_j e^b_k]
\nonumber\\
&=&
-[\epsilon_{jkl} \epsilon^{jmn} \hat{\Gamma}_b^n
e^a_m\; e^b_k \omega_a  
+\epsilon_{jkl}\; \frac{1}{2} \omega_{a,b}\; e^a_j e^b_k]
\nonumber\\
&=&
-[(e^a_k\; e^b_k \omega_a \Gamma_b^l  
-e^a_l\; e^b_k \omega_a \Gamma_b^k)  
+\epsilon_{jkl}\; \frac{1}{2} \omega_{a,b}\; e^a_j e^b_k]
\nonumber\\
&=&
-
[L^a \Gamma_a^l  
-e^a_l\; \omega_a \; e^b_k \Gamma_b^k  
+\epsilon_{jkl}\; \frac{1}{2} \omega_{a,b}\; e^a_j e^b_k]
\ea
where we used the spin connection of the triad and the Levi-Civita 
connection of the 3-metric. We continue
\ba \label{3.85}
&& \{\tilde{C}(M),\tilde{C}(N)\} -\tilde{C}_a(\vec{L}^a) = 
\int\;d^3x\;
\nonumber\\
&&
\{
-\frac{1}{2}\epsilon^{jkl}\; \tilde{R}^G_l\;e^a_j\; [{\cal L}_{\vec{L}} e^k]_a
+
\frac{1}{2}\; F_l\;
[L^a \Gamma_a^l  
-e^a_l\; \omega_a \; e^b_k \Gamma_b^k  
+\epsilon_{jkl}\; \frac{1}{2} \omega_{a,b}\; e^a_j e^b_k]
+
\frac{1}{2}\; \omega_a\;
e^a_j\; e^b_k\;\Gamma_b^k\; F_j
\}
\nonumber\\
&=& \int\;d^3x\;
\{
\frac{1}{2}\epsilon^{jkl}\; \tilde{R}^G_l\;e^a_j\; [{\cal L}_{\vec{L}} e^k]_a
+
\frac{1}{2}\; F_l\;
[L^a \Gamma_a^l  
+\epsilon_{jkl}\; \frac{1}{2} \omega_{a,b}\; e^a_j e^b_k]
\}
\ea
We have with $\tilde{\nabla}'$ acting on tensor indices only 
\ba \label{3.86}
&& \epsilon^{jkl} e^a_j
[{\cal L} e^k]_a
=
\epsilon^{jkl} e^a_j
(L^b\;\tilde{\nabla}'_b e^k_a+e^k_b\; \tilde{\nabla}'_a\; L^b)
\nonumber\\
&=&
\epsilon^{jkl} e^a_j
(-L^b\;\Gamma_b^{km} e_{am}+e^{bk}\; \tilde{\nabla}'_a\; \omega_b)
\nonumber\\
&=&
\epsilon^{jkl} 
(-L^b\;\Gamma_b^{kj}+e^b_k\; e^a_j\; \tilde{\nabla}'_a\; \omega_b)
\nonumber\\
&=&
-2 L^b\;\Gamma_b^j+\epsilon^{jkl}\; e^b_k\; e^a_j\; \omega_{b,a}
\nonumber\\
&=&
-(2 L^b\;\Gamma_b^j+\epsilon^{jkl}\; e^a_j\; e^b_k\; \omega_{a,b}
\ea
Thus 
\be \label{3.87}
\{\tilde{C}(M),\tilde{C}(N)\} -\tilde{C}_a(\vec{L}^a) 
= 
-\frac{1}{2}\int\;d^3x\;\epsilon^{jkl} e^a_j\;[{\cal L}_{\vec{L}} e^k]_a
[\tilde{R}^G_l+\frac{1}{2} F_l]
=-\frac{1}{2}\int\;d^3x\;\epsilon^{jkl} e^a_j\;[{\cal L}_{\vec{L}} e^k]_a\; 
\tilde{R}_l
\ee
As we have shown that $\tilde{C}_a, \tilde{R}_j$ equal $C_a,R_j$ up to 
constraints $P^t_I, T^j$ and that the $\{C,C\}$ bracket equals the 
$\{\tilde{C},\tilde{C}\}$ bracket up to $T^j$ constraints, we conclude that
the algebra of the $C,C_a$ closes in the usual fashion 
(hypersurface 
deformation algebra) modulo the rotation constraint $R_j$, the 
time gauge constraint $T_j$ and $P^t_I$.\\
\\
\\
{\bf Stability of constraint $T^j$}\\
\\
Since $T^j=m^j$ depends only on the $e_a^I$ we have $\{P^t_I,T^j\}=0
=\{T^j,T^k\}$ and 
since $R_j$ generates rotations $\{R_j,m_k\}\propto \epsilon_{jkl} T^l$ while 
$\{B_j,m_k\}=\{B^G_j,m_k\}\propto \delta_{jk} m_0$ is a non-singular matrix.
Next $\{\vec{C}(\vec{N}),T^j\}=-N^a T^j_{,a}$ since $T^j$ is a scalar. Finally
we note the important relation 
\ba \label{3.71}
\{P^{ab},m_I\} &=&
\{P^{(a}_J,m_I\}\; \hat{e}^{b)J}
=
[\{P^{(a}_J,\ln(\sqrt{-g^{tt}})\}\;m_I
-e^t_K\{P^{(a}_J,e_\nu^K\} \; e^\nu_I]\;  \hat{e}^{b)J}
\nonumber\\
&=&
[\{P^{(a}_J,\ln(\sqrt{-g^{tt}})\}\;m_I
+e^t_J\; e^{(a}_I]\;  \hat{e}^{b)J}
=[\{P^{(a)}_J,\ln(\sqrt{-g^{tt}})\}\; \hat{e}^{b)J}]\;m_I
\ea
where $e^t_J \hat{e}^{aJ}=q^{ab} e^t_J e_b^J=0$ was used. In particular 
we see that $\{P^{ab},T^j\}\propto T^j$. Therefore also $\{C(M),T^j\}\propto T^j$
because only the term $T(N)$ of $C^G$ acts non-trivially on $T^j$.
Therefore $T^j$ is stabilised by solving the condition 
$\{H,T^j\}=0$ uniquely for the Lagrange multiplier $v^{0j}$ of the boost 
constraint
$B_j$.  

The stability analysis stops at this point, there are no tertiary constraints.
 
\subsection{Constraint classification and Dirac brackets}
\label{s3.8}

We summarise the constraint structure found above:
\ba \label{3.88}
&& \{P^t_I,P^t_J\}=0,\;\;
\{P^t_I,G_{JK}\}\propto P^t_L,\;\;
\{P^t_I,C_a\}\propto P^t_J,\;\;
\{P^t_I,C\}=0,\;\;
\{P^t_I,T^j\}=0
\nonumber\\
&& \{G_{IJ},G_{KL}\}\propto G_{MN},\;\;
\{G_{IJ},C_a\}\propto G_{KL},\;\;
\{G_{IJ},C\}=0,\;\;
\{R_j, T^k\}\propto T^l\;\;
\{B_j, T^k\}\propto \delta_{jk}
\nonumber\\
&& \{C_a,C_b\}\propto C_c,\;\;
\{C_a,C\}\propto C,\;\;
\{C_a, T^j\}\propto T^k
\nonumber\\
&&
\{C,C\}\propto C_a,\; P^t_I,\; R_j,\; T_k,\;\;
\{C,T^j\}\propto T^k
\nonumber\\
&& 
\{T^j,T^k\}=0
\ea
The constraint classification is therefore very simple:\\
$P^t_I, R_j, C_a, C$ are first class constraints while $(B_j,T^k)$ form 
a second class pair. Setting $\{B_j(x),T_k(y)\}:=\Delta_{jk}(x,y)$ 
with inverse 
$\Delta^{jk}(x,y)$ the Dirac bracket is given by
\be \label{3.89}
\{f,g\}^\ast=\{f,g\} - \int\; d^3x\;d^3y\; 
[\{f,T_j(x)\}\;\Delta^{jk}(x,y)\;\{B_k(y),g\}-(f \leftrightarrow g)]
\ee
and which gives $\{T_j,g\}^\ast=0,\; \{B_j,g\}^\ast \propto R_j$ while 
\ba \label{3.90}
&& \{e_a^j(x),e_b^k(y)\}^\ast=0,\;
\{P^a_j(x),P^b_k(y)\}^\ast=0\;\; {\rm mod T},\;
\{P^a_j(x),e_b^k(y)\}^\ast=\delta^a_b \delta_j^k\delta(x,y)\;\; 
{\rm mod T},\;
\nonumber\\
&& \{\hat{\psi}_A(x),\hat{\psi}_B(y)\}^\ast
=\{\hat{\psi}_A^\ast(x),\hat{\psi}_B^\ast(y)\}^\ast=0,\;\;
\{\hat{\psi}_A(x),\hat{\psi}^\ast_B(y)\}^\ast=-i\delta_{AB} \delta(x,y)
\ea
where in the first relation we used $\{e_a^j,T^k\}=0$, in the second 
$\{P^a_j,m_k\}\propto m_k, 
\{P^a_j,e^t_k\}
=-e^t_L \{P^a_j,e_\mu^L\}e^\mu_k =e^t_j e^a_k \propto T^j$, 
in the third we used both of these and in the last 
$\{\hat{\psi}_A,T_j\}=\{\hat{\psi}_A^\ast,T_j\}=0$. 

It follows by construction of the Dirac bracket that we can set 
$B_j=T_j=0$ strongly (i.e. set $e_a^0\equiv 0$ and solve $B_j=0$ for 
$P^a_0$ which means $P^a_0=0$ when  $P^t_I=0$ since $B^F_j=0$ at $m_j=0$).
Moreover, the variables $e_t^I$ or equivalently $N^a,N$ are pure gauge.  
Accordingly, the phase space reduced by the second class constraints and 
the constraint $P^t_I$ is 
spanned by the canonical pairs $(e_a^j, P^a_j),\;
(\hat{\psi}_A,-i\hat{\psi}_A^\ast)$ subject to the constraints (dropping the 
tilde and hat and setting $2P^{ab}=P^{(a}_j e^{b)j},\; q_{ab}=e_a^j e_{bj}$ and redefining $-R_j$ to be 
$R_j$)
\ba \label{3.91}
R_j(\alpha^j) &=&\int\; d^3x\; \alpha^j\;
(\epsilon_{jkl} e_a^k\; P^{al}-\frac{1}{2}\hat{\psi}^\dagger \sigma_j
\hat{\psi})
\\
C_a(N^a) &=&\int\; d^3x \; (P^a_j [{\cal L}_{\vec{N}} e^j]_a
-\frac{i}{2}(\psi^\dagger [{\cal L}_{\vec{N}} \psi]-c.c.
\nonumber\\
C(N) &=& \int\; d^3x\; N\;(\frac{1}{\sqrt{\det(q)}}(P^{ab} P_{ab}-P^2/2)
-\sqrt{\det(q)} R[q]+\frac{i}{2}\;e^a_j\;[\psi^\dagger \sigma^j\; 
D_a\psi
-\chi^\dagger \sigma^j\; D_a\chi
-c.c.]-\hat{V})
\nonumber
\ea
with $R$ the Ricci scalar of $q_{ab},\;
D_a=\partial_a+\Gamma_a^k \tau_k$ and $\Gamma_a^j=-\epsilon_{jkl} 
\Gamma_a\;^{kl}$ the spin connection of $e_a^j$ and $\hat{V}$ the mass term 
in the Lagrangian without $\det(e)$ (we can add more fermionic 
species like the ones displayed).
These constraints form a 
first class algebra with respect to the Dirac bracket which equals the 
Poisson bracket when setting $T_j=0$. That algebra is explicitly given by 
\ba \label{3.92}
\{R(\alpha),R(\beta)\} &=& -R(\alpha \times \beta)
\nonumber\\
\{\vec{C}(\vec{u}),R(\alpha)\} &=& -R(u[\alpha])
\nonumber\\
\{C(f),R(\alpha)\} &=& 0
\nonumber\\
\{\vec{C}(\vec{u}),\vec{C}(\vec{v})\} &=& -\vec{C}([u,v])
\nonumber\\
\{\vec{C}(\vec{u}),C(f)\} &=& -C(u[f])
\nonumber\\
\{C(f),C(g)\} &=& -\vec{C}(\vec{w})
+\frac{1}{2}\;R(e^a \times [{\cal L}_{\vec{w}} e]_a)
\ea
with $w^a=q^{ab} (M N_{,b}-M_{,b} N)$. The reason for the appearance of the 
rotation constraint in the  last relation is that while $C$ is rotation 
invariant, $C_a$ is not, hence that rotation constraint has to be there to 
make both sides of the equation rotation invariant. 

\section{Conclusion and Outlook}
\label{s4}

The canonical or Hamiltonian treatment of general relativistic fermions is
surprisingly complicated as compared to purely bosonic theories. The reason
for this is that the spacetime diffeomorphism group does not have multi-valued
representations. Therefore there is no straightforward ``gauging'' of the 
Lorentz or Poincar\'e group for fermionic fields while for bosonic fields 
the corresponding univalent representations exist and are given by standard
tensor calculus. 

To arrive at general relativistic spinor field descriptions one therefore 
must expand the field content of GR (the spacetime metric) and introduce 
a tetrad. A tetrad is at the same time a spacetime tensor field and a Lorentz
tensor field and this makes it possible to accommodate the local Lorentz group
into the latter tensor structure. In this fashion, the local Lorentz group
and the spacetime diffeomorphism group become largely independent of each 
other, they are identified only when considering a flat non-dynamic Minkowski
metric as background which has the spacetime Lorentz group as a symmetry group,
that is, a subgroup of the full spacetime diffeomorphism group.

In most treatments of general relativistic spinor fields one uses a first 
order formulation. That is, the spacetime Lorentz connection is considered 
as a configuration field independent of the tetrad field. Such a formulation 
leads to non-vanishing torsion of the connection with respect to the tetrad
and to Hamiltonians which are quartic in the spinor fields. Motivated by the 
desire to arrive at a ``minimal general relativistic extension'' of the 
standard model, in this work we instead chose the second order formulation 
in which the Lorentz connection is uniquely fixed by the tetrad from the 
outset to be the torsion free spin connection which thus avoids quartic 
fermion terms. The geometric part of the Lagrangian is then still        
given by the Einstein-Hilbert expression. The price to pay is that the 
Hamiltonian analysis is more complicated due to the appearance of second 
order derivatives. 

That these complications can nevertheless be dealt with was shown in the seminal
work \cite{1} which however seems to be largely ignored in the literature. 
In this work we deviated from \cite{1} in the following aspect: in \cite{1}
the authors work with the Lagrangian fermion fields. These fields however
do not have canonical (anti) brackets. On the other hand the algebra of 
constraints with respect to these non-canonical (anti) brackets is first class. 
The authors 
then introduce a gauge fixing condition (time gauge) of the boost constraint 
and a corresponding Dirac bracket which turns the (anti) brackets canonical.
By contrast, in this paper we work with an equivalent set of fermion fields 
which do have canonical anti-brackets. The corresponding algebra of 
constraints then however is no longer first class when Dirac mass terms are present and gets augmented as 
compared to \cite{1} by an additional constraint which is a second class 
partner with the boost constraint. This additional constraint is not 
surprisingly the time gauge condition of \cite{1}.

To work with manifestly canonical brackets is mandatory if one wants 
to quantise the theory because it is difficult if not impossible 
to find Hilbert space representations of complicated (anti-) bracket 
relations and adjointness conditions. It is then conceptually appealing
to see that the unique canonical structure that we work with also uniquely 
selects the time gauge as a second class constraint. This changes the status 
of time gauge from one of infinitely many possible, albeit convenient,
gauge fixing conditions to become a dynamically selected structure of the 
theory.

Even if the Dirac analysis had not yielded the time gauge as an additional
secondary constraint, one could have still imposed it as a partial gauge 
fixing of the local Lorentz gauge freedom. This would not have changed the 
final description of the system above in which only the rotational constraint
is kept. In fact, there is a strong  
mathematical motivation to do so from quantum field theory \cite{13} because
the mathematical formulation of quantum gauge field theories with non-compact
gauge group is currently not under sufficient mathematical control. Imposing
the time gauge by force or by dynamical reasons renders the remaining 
gauge freedom to be that of the rotation group which is compact and whose 
quantum field formulation {\it is} under control. Note that a canonical 
self-dual connection 
formulation of Lorentizian vacuum General Relativity 
including matter \cite{23}, \cite{24}
with, as in \cite{1}, only first class constraints 
is available \cite{5} 
but there 
one needs to deal not only with the non-compactness of
$SL(2,\mathbb{C})$ but also, as in \cite{1},
with non-canonical adjointness relations which 
are complicated if not impossible to quantise (i.e. to find Hilbert space 
representations thereof). 
By contrast, in our formulation we have canonical adjointness relations for 
all geometry and matter degrees of freedom, however, in the presence of 
fermionic matter the constraint algebra is no longer first class 
(with only bosonic matter and in particular in the vacuum case our 
constraint algebra is still first class 
including boosts using only the gravitational part of the Lorentz 
constraint $G^G_{IJ}=2\;e_{\mu[I } P^\mu_{J]}$ and the standard ADM 
expressions for $C,C_a$ using $q_{ab}:=e_a^I e_{bI},\; 
2\;P^{ab}:=P^{(a}_I\; q^{b)c}\; e_{cI}$ which are obtained by dropping
the fermion terms). We have explicitly detected the second class character 
of the constraints, which arose in the brackets between Hamiltonian 
constraints, already in the piece between fermionic derivative 
and  Dirac mass terms. However, a more 
detailed analysis reveals that there are also contributions to those 
brackets proportional to the time gauge from the other parts of the 
fermionic contribution of the Hamiltonian constraint.

Note that the failure of the Lagrangian fields $\psi,\psi^\ast$ and even the 
fields $\tilde{\psi},\tilde{\psi}^\ast,\; \tilde{\psi}=[\det(q)]^{1/4} \psi$
to have canonical anti brackets is precisely due to a non vanishing time 
gauge $T^j=m^j\propto e_a^0 \not=0$. Therefore the second class character
of the constraints including time gauge constraint with canonical brackets 
versus the first class character of the constraints without time gauge 
constraints but with non-canonical brackets are due to the presence of the 
same non vanishing object which is $T^j$. One cannot have a first class 
algebra and canonical brackets at the same time thus removing the boost and 
time gauge second class partners prior to quantisation is mandatory when 
fermions are present.    

In this work we have neglected boundary conditions on the various fields 
which need to be imposed when non-compact (e.g. asymptotically flat) 
spacetimes are considered. These do no not alter our local analysis and also 
do not change the results as compared to the 
already existing literature, e.g. \cite{24}.  

One needs not stop at the boost constraint when reducing the gauge degrees 
of freedom
but may also perform a further reduction of the rotation constraint by 
imposing an additional gauge fixing condition. In \cite{22} we propose 
the so called ``upper triangular'' gauge as a suitable gauge fixing condition
which is close in character to an axial gauge of Yang-Mills type 
of gauge symmetries. In this way one gets back to a description of the theory
just in terms of three metrics and conjugate momenta as in the vacuum case. 
By inserting the solution of the rotation constraint into the Hamiltonian
one necessarily reintroduces quartic fermion terms into the Hamiltonian for 
the very same reason that such terms appear in the QED Hamiltonian when one 
solves the electromagnetic Gauss constraint for the longitudinal part of the 
electric field.    

Finally we mention that the choice of the first or second order Lagrangian 
leading to torsion or not in the presence of fermions is phenomenologically 
not unimportant even with current technology in view of the possibility that 
gravitational decoherence, i.e. treating the gravitational field as 
environment or bath in an open quantum system, may serve as a quantum gravity fingerprint, see \cite{25}
for recent developments and references therein.

\end{document}